\RequirePackage[T1]{fontenc}
\documentclass[journal,10pt,letterpaper]{IEEEtran}
\usepackage[left=0.68in,right=0.68in,top=0.7in,bottom=1in,columnsep=0.16667in]{geometry}

\usepackage{amsmath,amssymb,amsthm,bm,booktabs}
\usepackage{tikz,xcolor,tabularx,graphicx}
\usetikzlibrary{shadings,patterns,fadings}
\usepackage[bookmarks=false, hidelinks]{hyperref}
\usepackage[noadjust]{cite}

\newtheorem{theorem}{Theorem}
\newtheorem{definition}{Definition}
\newtheorem{lemma}{Lemma}
\newtheorem{proposition}{Proposition}
\newtheorem{corollary}{Corollary}

\newtheorem{example}{Example}
\newtheorem{construction}{Construction}

\newcommand{\F}{\mathbb F}

\newcommand{\mat}[1]{\mathbf{#1}}
\newcommand{\vect}[1]{\mathbf{#1}}
\DeclareMathOperator{\rank}{rank}
\DeclareMathOperator{\col}{col}
\DeclareMathOperator{\supp}{supp^{blk}}
\title{Universal Bandwidth Bounds for Linear Code Conversion}
\author{Songping Ge, Anina Gruica, Han Cai, Xiaohu Tang, and Stanislav Kruglik
\thanks{Songping Ge and Xiaohu Tang are with the School of Mathematics, Southwest Jiaotong University, Chengdu, China (e-mail: gesongping@my.swjtu.edu.cn; xhutang@swjtu.edu.cn).}
\thanks{Anina Gruica is with the Institute of Mathematics, University of Zurich, Zurich, Switzerland (e-mail: anina.gruica@math.uzh.ch).}
\thanks{Han Cai is with the School of Information Science and Technology, Southwest Jiaotong University, Chengdu, China (e-mail: hancai@aliyun.com).}
\thanks{Stanislav Kruglik is with the Department of Electrical and Photonics Engineering, Technical University of Denmark, Kongens Lyngby, Denmark (e-mail: stakr@dtu.dk).}
\thanks{Parts of this work have been accepted for presentation at 2027 IEEE Information Theory Workshop (ITW) \cite{ge2027Universal}.}}

\makeatletter
\let\itworiginalbibitem\@bibitem
\def\@bibitem#1{%
  \ifcsname itwnewref@#1\endcsname\color{blue}\else\color{black}\fi
  \itworiginalbibitem{#1}}
\makeatother

\begin{document}
\maketitle
\begin{abstract}
Convertible codes enable distributed storage systems to adapt  code rate with reduced communication costs. In this paper, we establish universal bandwidth bounds for linear code conversion in both the merge and split regimes. We first derive rank-based and partition-based bounds. Second, we further derive simplified bounds based on block generalized Hamming weights. Our framework recovers existing bounds for scalar linear codes, MDS codes and locally recoverable codes and yields strictly tighter bounds for certain MDS parameters.  Finally, we construct an optimal convertible code for practical codes from EVENODD to RDP codes that attains rank-based bound for the stacked $(5,3,2)_2$ EVENODD.
\end{abstract}
\begin{IEEEkeywords}Convertible codes, conversion bandwidth, generalized Hamming weights, distributed storage, locally recoverable codes.
\end{IEEEkeywords}

\section{Introduction}

Distributed storage systems employ erasure codes to provide data reliability while reducing storage overhead. Different code families, such as maximum distance separable (MDS) codes~\cite{singleton1964maximum} and locally recoverable codes (LRCs)~\cite{gopalan2012locality}, offer different tradeoffs among storage efficiency, fault tolerance, and repair complexity. As storage systems evolve, their coding configurations may need to be adjusted to accommodate changing reliability requirements and device failure rates~\cite{kadekodi2019cluster}. Conventional decoding and re-encoding can incur substantial communication costs. To address this problem, Maturana and Rashmi~\cite{maturana2022convertible} introduced convertible codes, which enable efficient transitions between different coding configurations.

Convertible codes have been extensively studied for MDS codes, with particular emphasis on minimizing access costs and conversion bandwidth in the merge and split regimes~\cite{maturana2022convertible,ge2026mds,singhvi2026lowerTIT,maturana2020access,maturana2022bandwidth,maturana2023bandwidth,wang2026lower,wang2026explicit}. Subsequent studies extended code conversion to LRCs and established corresponding bounds and constructions~\cite{maturana2023locally,kong2024locally,ge2026locally,chopra2026bandwidthISIT,shi2026bounds}. Recent developments have also considered polynomial evaluation codes~\cite{ge2026convertible}, minimum storage regenerating codes~\cite{yang2026convertible}, and heterogeneous storage systems~\cite{gruica2026convertible}. Beyond these specific code families, Gruica et al.~\cite{gruica2026linear} established lower bounds on access cost for scalar linear code conversion in the merge regime through generalized Hamming weights. Further studies investigated bandwidth-optimal MDS conversions in the split regime~\cite{wanghu2026split}, information-theoretic bounds for LRC conversions~\cite{chopra2026globalbandwidth}, sub-packetization requirements for MDS conversions~\cite{ramkumar2026merge}, entropy and length profiles~\cite{ge2026elp}, and structured polynomial evaluation constructions~\cite{ge2026skew}.

Despite these developments, a general characterization of conversion bandwidth for linear codes with arbitrary sub-packetization remains limited. In particular, existing bounds often depend on specific properties of the underlying code families. This motivates the study of universal bandwidth bounds that incorporate both the initial and final code structures and apply to general conversion regimes.

In this paper, we study conversion bandwidth for arbitrary linear codes with preset unchanged nodes. Our main contributions are summarized as follows.

\begin{itemize}
    \item \textit{Universal bandwidth bounds:}
    We establish rank-based and partition-based bandwidth bounds for general linear code conversion, including both the merge and split regimes. The partition-based bound $\Delta_{\mathrm{part}}$ refines the rank-based bound $\Delta_{\rank}$.

    \item \textit{Bounds based on block generalized Hamming weights:}
    We derive two simplified bounds using block generalized Hamming weights, i.e., $\Delta_{\mathrm{GHW}}$ and their averaged constraints, i.e., $\Delta_{\mathrm{avg}}$. The resulting four bounds satisfy
    \begin{equation*}
        \Delta_{\mathrm{part}}
        \ge \Delta_{\rank}
        \ge \Delta_{\mathrm{GHW}}
        \ge \Delta_{\mathrm{avg}}.
    \end{equation*}

    \item \textit{Comparison with existing bounds:}
    We show that our framework recovers existing bandwidth bounds for scalar linear codes~\cite{gruica2026linear}, linear MDS codes~\cite{maturana2023bandwidth}, and linear LRCs~\cite{chopra2026globalbandwidth}. For MDS conversions, we explicitly characterize the improvement of $\Delta_{\mathrm{GHW}}$ over the known MDS bound for a parameter family and establish a necessary divisibility condition on sub-packetization for attainable $\Delta_{\mathrm{MDS}}$.

    \item \textit{Optimal code conversion for practical codes:}
    We construct a bandwidth-optimal conversion from EVENODD codes~\cite{blaum1995evenodd} to RDP codes~\cite{Corbett2004RDP}. This construction achieves a read bandwidth of $13K/18$, where $K$ is the total message length.
\end{itemize}

The remainder of this paper is organized as follows. Section~II introduces the necessary preliminaries. Section~\ref{sec:universal} establishes universal bandwidth bounds for linear code conversion. Section~IV develops bandwidth bounds based on block generalized Hamming weights. Section~\ref{sec:cross-family} compares the proposed bounds with existing results and presents an optimal conversion from EVENODD to RDP. 

\section{Preliminaries}
We introduce some notation used throughout this paper. Let $[a,b]$ denote the set $\{a,a+1,\dots,b\}$ for integers $a\le b$, and $[a]$ denote the set $[1,a]$. We denote by $\mathbb F_q$ the finite field with $q$ elements, where $q$ is a prime power. We use $H_q(\cdot)$ to denote entropy computed using logarithms to base $q$. For any matrix $\mathbf M$ over $\mathbb F_q$, denote $\col\mathbf M$ and $\mathrm{row}\mathbf M$ as the column and row spaces of $\mathbf M$, respectively.

An $(n,k,\alpha)_q$ linear code~$\mathcal C$ is a subspace of $\mathbb F_q^{\alpha n}$ with dimension $\alpha k$. A codeword $\mathbf c=(\mathbf c_1,\mathbf c_2,\dots,\mathbf c_n)\in\mathcal C$ is stored across $n$ nodes, with node $i$ storing the vector $\mathbf c_i\in\mathbb F_q^\alpha$ of $\alpha$ subsymbols. The generator matrix $\mathbf G$ of $\mathcal C$ is an $\alpha k\times \alpha n$ full-rank matrix over $\mathbb F_q$ such that $\mathcal C=\{ \mathbf m \mathbf G : \mathbf m\in\mathbb F_q^{\alpha k} \}$ where $\mathbf m$ is called a message vector. An $(n,k,\alpha)_q$ linear code $\mathcal C$ is called an maximum distance separable (MDS) code if any $k$ nodes determine the message.

\subsection{Convertible codes}\label{sec:general-model}

We recall the definition of convertible codes in \cite{maturana2023bandwidth} and consider more general case as in \cite{ge2026mds}. Given two positive integers $\lambda_I$ and $\lambda_F$, we denote $*_\mathbf I=(*_{I_1},\dots,*_{I_{\lambda_I}})$ and $*_\mathbf F=(*_{F_1},\dots,*_{F_{\lambda_F}})$ for $*\in\{k,n\}$.

\begin{definition}[Convertible code]\label{def:general-conversion}
Let $\lambda_{\mathrm I},\lambda_{\mathrm F}$ and $\alpha$ be positive integers. A convertible code $(\mathcal C_\mathbf I,\mathcal C_\mathbf F,\sigma)$ with parameters $(n_\mathbf I,k_\mathbf I,n_\mathbf F,k_\mathbf F,\alpha)$ consists of
\begin{enumerate}
	\item $\lambda_I$ initial codes $\{\mathcal C_{I_i}\}$, where $\mathcal C_{I_i}$ is an $(n_{I_i},k_{I_i},\alpha)_q$ code for all $i\in[\lambda_I]$;
	\item $\lambda_F$ final codes $\{\mathcal C_{F_j}\}$, where $\mathcal C_{F_j}$ is an $(n_{F_j},k_{F_j},\alpha)_q$ code for all $j\in[\lambda_F]$;
	\item an injective conversion map (procedure) $\sigma: \mathcal C_\mathbf I\to\mathcal C_\mathbf F$, where $\mathcal C_\mathbf I=\prod_{i=1}^{\lambda_I}\mathcal C_{I_i}$ and $\mathcal C_\mathbf F=\prod_{j=1}^{\lambda_F}\mathcal C_{F_j}$.
\end{enumerate}
\end{definition}

If $\lambda_I>1,\lambda_F=1$, the convertible code $(\mathcal C_\mathbf I,\mathcal C_\mathbf F,\sigma)$ is called in the \textit{merge} regime. If $\lambda_I=1,\lambda_F>1$, the convertible code $(\mathcal C_\mathbf I,\mathcal C_\mathbf F,\sigma)$ is called in the \textit{split} regime. In this paper, we consider nontrivial case $k_{I_i}\ge 1$ for all $i\in[\lambda_I]$.

The conversion procedure should keep the total information from initial codes to final codes. We focus on linear and information-preserving conversion maps, i.e.,
\begin{equation}\label{def:K}
	K=\alpha\sum_{i=1}^{\lambda_{\mathrm I}}k_{I_i}
 =\alpha\sum_{t=1}^{\lambda_{\mathrm F}}k_{F_t}.
\end{equation}

\begin{figure}[t]
\centering
\resizebox{\columnwidth}{!}{%
\input{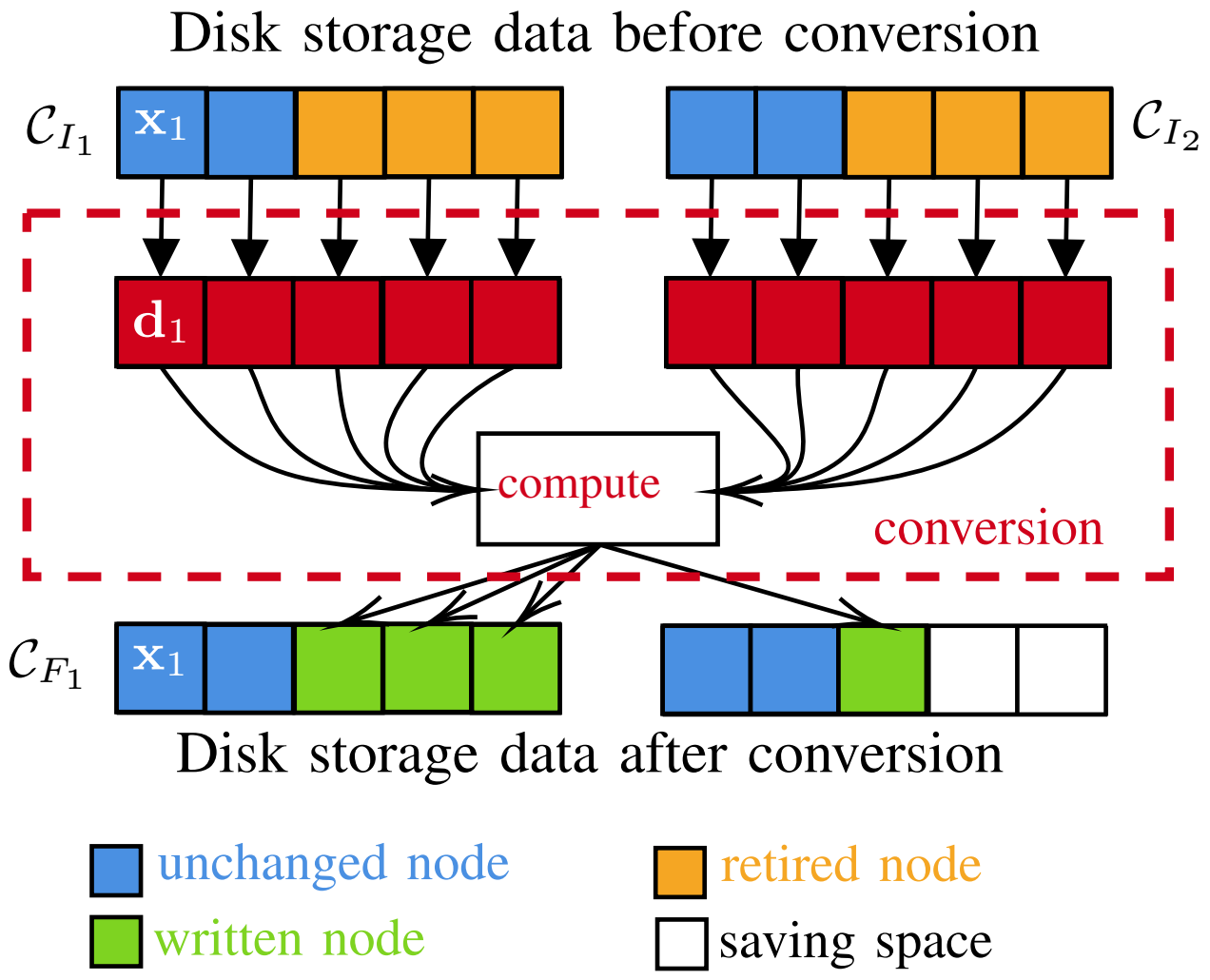}
}
\caption{Model of data transmitted in conversion. Converting $\mathcal C_{I_1}\times\mathcal C_{I_2}$ to $\mathcal C_{F_1}$, in conversion procedure, each initial node $v$ stores $\mathbf x_v$ and transmits a read vector $\mathbf d_v=f_v(\mathbf x_v)$. The coordinator computes written symbols using read vectors. The colored eight nodes views as a codeword of $\mathcal C_{F_1}$ after conversion.}
\label{fig_conversion}
\end{figure}

In code conversion, the nodes in initial and final codes are partitioned to three categories. For each initial code $\mathcal C_{I_i}$ for $i\in[\lambda_I]$, let $V_i$ be the node index set of $\mathcal C_{I_i}$. The total initial node index set is disjoint union $V=\bigsqcup_{i=1}^{\lambda_I}V_i$. Then, we consider following categories:
\begin{enumerate}
\item \textit{unchanged node:} the nodes keep both in initial codes and final codes. Let $U_i\subseteq V_i$ be the unchanged node index set of the initial code $\mathcal C_{I_i}$ for $i\in[\lambda_I]$.
\item \textit{retired node:} the nodes are not unchanged in initial codes. Let $P_i=V_i\setminus U_i$ be the retired node index set of the initial code $\mathcal C_{I_i}$ for $i\in[\lambda_I]$.
\item \textit{written node:} the nodes are not unchanged in final codes. Let $W_j$ be the written node index set of the final code $\mathcal C_{F_j}$ for $j\in[\lambda_F]$.
\end{enumerate}
We also denote $W=\bigsqcup_{j=1}^{\lambda_F}W_j$ be total written node index set in all final codes. Hence, the total final node index set is disjoint union $\bigsqcup_{j=1}^{\lambda_F}W_j\sqcup\bigsqcup_{i=1}^{\lambda_I}U_i$. Figure~\ref{fig_conversion} shows the role of these three types of nodes in actual systems for the simple case $\lambda_I=2,\lambda_F=1$.

We use a common set of node labels for the initial and final codes, so that each unchanged node is identified by the same label before and after conversion, i.e., $\sigma(\mathbf c_\mathbf I)|_{U}=\mathbf c_\mathbf F|_{U}$.

Note that if total unchanged node index set $U=\bigsqcup_{i=1}^{\lambda_I}U_i$ are fixed, then total retired node index set $P=\bigsqcup_{i=1}^{\lambda_I}P_i=V\setminus U$ in all initial codes and total written node index set $W$ in all final codes are fixed. Hence, we will consider the following family of convertible codes.

\begin{definition}[Convertible code with fixed unchanged nodes]
	For given $\mathcal C_\mathbf I,\mathcal C_\mathbf F$ with fixed unchanged node index set $U$, denote $(\mathcal C_\mathbf I,\mathcal C_\mathbf F,U)$ as the set of convertible codes $(\mathcal C_\mathbf I,\mathcal C_\mathbf F,\sigma)$ for all linear and information-preserving conversion map $\sigma:\mathcal C_\mathbf I\to\mathcal C_\mathbf F$.
\end{definition}

\subsection{The direct sum approach}

    Under the linearity and assumption \eqref{def:K} following Definition  \ref{def:general-conversion}, the injective conversion map $\sigma$ is an isomorphism from $\mathcal C_\mathbf I$ onto $\mathcal C_\mathbf F$. This inspires us directly consider the direct sum in Section \ref{sec:universal} for general $\lambda_I$ and $\lambda_F$.

	Let $\mathbf G_{I_i}$ be the $\alpha k_{I_i}\times \alpha n_{I_i}$ generator matrix over $\mathbb F_q$ of the initial code $\mathcal C_{I_i}$ for $i\in[\lambda_I]$. Then, the direct sum $\mathcal C_\mathbf I$ has generator matrix
\begin{equation*}
	\mat G_{\mathbf I}= \mathrm{diag}(\mathbf G_{I_1},\mathbf G_{I_2},\dots,\mathbf G_{I_{\lambda_I}}).
\end{equation*}
Similarly, let $\mathbf G_{F_j}$ be the $\alpha k_{F_j}\times \alpha n_{F_j}$ generator matrix over $\mathbb F_q$ of the final code $\mathcal C_{F_j}$ for $j\in[\lambda_F]$. Thus, the direct sum $\mathcal C_\mathbf F$ has generator matrix
\begin{equation*}
	\mat G^*_{\mathbf F}	=\mathrm{diag}(\mathbf G_{F_1},\mathbf G_{F_2},\dots,\mathbf G_{F_{\lambda_F}}).
\end{equation*}
Since the conversion map $\sigma$ is a linear isomorphism, there exists a unique invertible matrix $\mathbf T_\sigma\in\F_q^{K\times K}$ such that
\begin{equation*}
	\sigma(\mathbf m\mathbf G_\mathbf I) = \mathbf m\mathbf G_\mathbf F
\end{equation*}
for any message vector $\mathbf m=(\mathbf m_1,\mathbf m_2,\dots,\mathbf m_{\lambda_I})$, where $\mathbf m_i\in\mathbb F_q^{\alpha k_{I_i}}$ for $i\in[\lambda_I]$ and $\mathbf G_\mathbf F=\mathbf T_\sigma\mathbf G^*_\mathbf F$. Throughout this paper, we use $\mathbf G_\mathbf F$ as the generator matrix of $\mathcal C_\mathbf F$.

Note that each node corresponding to $\alpha$ columns of generator matrix of a initial or final code. For a node index set $S$ in the relevant code, let $\mathbf G_\mathbf I|_S$ and $\mathbf G_\mathbf F|_S$ denote the corresponding $\alpha|S|$ columns in $\mathbf G_\mathbf I$ and $\mathbf G_\mathbf F$, respectively. The same is for generator matrices $\mathbf G_{I_i}$ for $i\in[\lambda_I]$ and $\mathbf G_{F_j}$ for $j\in[\lambda_F]$.

Recall the property of unchanged nodes which keep both in initial codes and final codes. Hence, $(\mathbf m\mathbf G_\mathbf I)|_U = (\mathbf m\mathbf G_\mathbf F)|_U$. This equation holds for all message vectors in $\mathbb F_q^K$, which implies a fact that there exist $\mathbf G_\mathbf I$ and $\mathbf G_\mathbf F$ such that
\begin{equation*}
    \mathbf G_\mathbf I|_U = \mathbf G_\mathbf F|_U.
\end{equation*}
For the convenience of discussion, for uniform message vector $\mathbf m\in\mathbb F_q^K$ and any sets $S_1\subseteq V, S_2\subseteq U\sqcup W$, denote
\begin{equation*}
	\mathbf x_{S_1} =\mathbf m\mathbf G_\mathbf I|_{S_1},\
	\mathbf y_{S_2} =\mathbf m\mathbf G_\mathbf F|_{S_2},
\end{equation*}
where $*_v, *\in\{\mathbf x,\mathbf y\}$ for the set $\{v\}$ contains one element.

\subsection{Bandwidth cost}

In the code conversion, there is a \textit{trivial case} for each initial node that is read all $\alpha$ symbols in this node. To reduce communication overhead, we are most interested in the minimum number of symbols (including symbols after local calculations on nodes, e.g., node $i$ stores symbols $a,b$, we can read calculated symbol $a+b$ or $ab$) that need to be read from each node of the initial codes for valid conversion map, which allowed us employ more nodes to reduce the total symbols downloaded analogizing with regenerating codes~\cite{dimakis2010network}.

Denote the \textit{read vector} from the initial node $v\in V$ by
\begin{equation*}
	\mathbf d_v = f_v(\mathbf x_v) \in \mathbb F_q^{\beta_v},
\end{equation*}
where $f_v:\mathbb F_q^\alpha\to\mathbb F_q^{\beta_v}$ is a deterministic function, and $\beta_v$ is an integer with $0\le \beta_v\le \alpha$. The restriction $\beta_v\le\alpha$ comes from the trivial case for each initial node. For any set $S\subseteq V$, denote
\begin{equation*}
	\mathbf d_S = (\mathbf d_v)_{v\in S}.
\end{equation*}

After determining the read vector $\mathbf d_v$ from each initial node $v\in V$, the contents $\mathbf y_W$ of the newly written nodes can be constructed by the collection of read vectors $\mathbf d_V$, which means
\begin{equation}
    H_q(\mathbf y_W\mid\mathbf d_V)=0.
    \label{eq:protocol}
\end{equation}

Finally, we count the \textit{total bandwidth} $\gamma$ required by code conversion. On the one hand, the \textit{read bandwidth} $\gamma_R$ is the length of collection of read vector $\mathbf d_V$. On the other hand, the \textit{write bandwidth} $\gamma_W$ is the number of symbols in written nodes. That means

\begin{equation}\label{total bandwidth}
    \gamma=\gamma_R+\gamma_W
    =\sum_{v\in V}\beta_v+\alpha|W|.
\end{equation}

\section{Universal Bandwidth Bounds}\label{sec:universal}

\subsection{Bounds from optimization problem}

We use the standard entropy and conditional mutual-information identities~\cite{mackay2003information}. At the beginning, we recall the relationship between entropy and rank of a matrix.

\begin{lemma}[{\cite[Thm.~3.3]{yeung2005network}}]\label{lem:rank=Hq}
	Let $d,n$ be nonnegative integers, and let $\mathbf z$ be uniformly distributed over $\mathbb F_q^d$. For any $d\times n$ matrix $\mathbf A$ over $\mathbb F_q$ with rank $r$, where $0\le r\le\min\{d,n\}$. Then, $H_q(\mathbf z\mathbf A)=r$.
\end{lemma}

\begin{lemma}
\label{lem:common-information}
Let $\mathbf z$ be uniform on $\mathbb F_q^d$, and let matrices
$\mathbf A,\mathbf D,\mathbf Q$ have $d$ rows. Put 
$\mathcal A=\col\mathbf A$, $\mathcal D=\col\mathbf D$, and
$\mathcal Q=\col\mathbf Q$. If
$\mathcal A\cap\mathcal D\subseteq\mathcal Q\subseteq\mathcal A$,
then $\mathbf z\mathbf A$ and $\mathbf z\mathbf D$ are conditionally
independent given $\mathbf z\mathbf Q$. For any deterministic function
$g$, this implies $H_q(g(\mathbf z\mathbf D)\mid\mathbf z\mathbf Q)=H_q(g(\mathbf z\mathbf D)\mid\mathbf z\mathbf A)$.
\end{lemma}
\begin{proof}
According to Lemma \ref{lem:rank=Hq}, we have
\begin{equation*}
\begin{split}
	&I_q(\mathbf z\mathbf A;\mathbf z\mathbf D\mid\mathbf z\mathbf Q)\\
	&= H_q(\mathbf z\mathbf A,\mathbf z\mathbf Q)+ H_q(\mathbf z\mathbf D,\mathbf z\mathbf Q)- H_q(\mathbf z\mathbf A,\mathbf z\mathbf D,\mathbf z\mathbf Q)- H_q(\mathbf z\mathbf Q)\\
	&= H_q(\mathbf z[\mathbf A,\mathbf Q])+ H_q(\mathbf z[\mathbf D,\mathbf Q])- H_q(\mathbf z[\mathbf A,\mathbf D,\mathbf Q])- H_q(\mathbf z\mathbf Q)\\
	&= \mathrm{rank}[\mathbf A,\mathbf Q]+ \mathrm{rank}[\mathbf D,\mathbf Q]- \mathrm{rank}[\mathbf A,\mathbf D,\mathbf Q]- \mathrm{rank}\mathbf Q\\
	&= \dim(\mathcal A+\mathcal Q)+\dim(\mathcal D+\mathcal Q)- \dim(\mathcal A+\mathcal D+\mathcal Q)-\dim(\mathcal Q).
\end{split}
\end{equation*}
Since $\mathcal A\cap\mathcal D\subseteq\mathcal Q\subseteq\mathcal A$, we have $\mathcal D\cap\mathcal Q\subseteq \mathcal D\cap\mathcal A\subseteq\mathcal D\cap\mathcal Q$ and
\begin{equation*}
\begin{split}
	\dim(\mathcal A+\mathcal Q) &= \dim\mathcal A,\\
	\dim(\mathcal D+\mathcal Q) &= \dim\mathcal D+\dim\mathcal Q-\dim(\mathcal D\cap \mathcal Q)\\
	&= \dim\mathcal D+\dim\mathcal Q-\dim(\mathcal D\cap \mathcal A),\\
	\dim(\mathcal A+\mathcal D+\mathcal Q) &= \dim(\mathcal A+\mathcal D) \\
	&= \dim\mathcal A+\dim\mathcal D-\dim(\mathcal A\cap \mathcal D).
\end{split}
\end{equation*}
Therefore, $I_q(\mathbf z\mathbf A;\mathbf z\mathbf D\mid\mathbf z\mathbf Q)=0$. Since $g(\mathbf z\mathbf D)$ is determined by $\mathbf z\mathbf D$, we have $I_q(\mathbf z\mathbf A;g(\mathbf z\mathbf D)\mid\mathbf z\mathbf Q)=0$, which implies
\begin{equation}\label{eqn1}
	0 = H_q(g(\mathbf z\mathbf D)\mid\mathbf z\mathbf Q) - H_q(g(\mathbf z\mathbf D)\mid\mathbf z\mathbf Q,\mathbf z\mathbf A).
\end{equation}
By the assumption $\mathcal Q\subseteq\mathcal A$, there exists a matrix $\mathbf L$ over $\mathbb F_q$ such that $\mathbf Q = \mathbf A\mathbf L$. Hence, $\mathbf z\mathbf Q$ is determined by $\mathbf z\mathbf A$, which implies
\begin{equation*}
	H_q(g(\mathbf z\mathbf D)\mid\mathbf z\mathbf Q,\mathbf z\mathbf A)
	= H_q(g(\mathbf z\mathbf D)\mid\mathbf z\mathbf A).
\end{equation*}
Combining with \eqref{eqn1}, we have $H_q(g(\mathbf z\mathbf D)\mid\mathbf z\mathbf Q)=H_q(g(\mathbf z\mathbf D)\mid\mathbf z\mathbf A)$, which completes the proof.
\end{proof}

We will show the main conclusion for convertible codes with arbitrary positive $\lambda_I$ and $\lambda_F$, which means the following theorem applies to merging and splitting.

\begin{theorem}\label{thm:joint-target}
Let $(\mathcal C_\mathbf I,\mathcal C_\mathbf F,\sigma)\in(\mathcal C_\mathbf I,\mathcal C_\mathbf F,U)$ be a convertible code. For any $S\subseteq V$, denote
\begin{equation}\label{eqn:rank}
	\rho_S=\rank[\mathbf G_\mathbf I|_{S},\mathbf G_\mathbf F|_{W}]-\rank\mathbf G_\mathbf I|_{S}.
\end{equation}
Then, the read vector $\mathbf d_V$ satisfies
\begin{equation}\label{eq:joint-rank}
\sum_{v\in V\setminus S}\beta_v\ge \rho_S.
\end{equation}
Moreover, \eqref{eq:joint-rank} can be refined as follows. Denote
\begin{equation*}
	r_S=\rank\mathbf G_\mathbf I-\rank\mathbf G_\mathbf I |_{S} = K-\rank\mathbf G_\mathbf I |_{S},
\end{equation*}
and let $\mathbf L_S\in\mathbb F_q^{r_S\times K}$ have rows forming a basis of
\begin{equation}\label{eqn2}
	\mathrm{row}(\mathbf L_S)=\{\mathbf m\in\mathbb F_q^K:\mathbf m\mathbf G_\mathbf I|_{S}=0\}.
\end{equation}
For each partition $\Lambda=(A_1,\ldots,A_m)$ of $V\setminus S$ into $m\ge2$ nonempty sets, denote
\begin{equation}\label{eqn3}
	\kappa_{S,\Lambda}=\dim\sum_{i=1}^m\bigl(\col(\mathbf L_S\mathbf G_\mathbf F|_{W})\cap\col(\mathbf L_S\mathbf G_\mathbf I|_{A_i})\bigr).
\end{equation}
The bound \eqref{eq:joint-rank} is refined as
\begin{equation}\label{eq:joint-part}
\sum_{v\in V\setminus S}\min\{\beta_v,\rank\mathbf G_\mathbf I|_{\{v\}}\}
\ge\left\lceil \rho_S+\frac{\rho_S-\kappa_{S,\Lambda}}{m-1}\right\rceil.
\end{equation}
\end{theorem}
\begin{proof}
Let $\mathbf m=(\mathbf m_1,\dots,\mathbf m_{\lambda_I})$ be a message vector uniformly distributed over $\mathbb F_q^{K}$. According to Lemma \ref{lem:rank=Hq}, we have 
\begin{equation}\label{eqn9}
\begin{split}
	H_q(\mathbf y_W\mid\mathbf x_S)
	&= H_q(\mathbf y_W,\mathbf x_S)-H_q(\mathbf x_S)\\
	&= H_q(\mathbf m[\mathbf G_\mathbf F|_W,\mathbf G_\mathbf I|_S])-H_q(\mathbf m\mathbf G_\mathbf I|_S)\\
	&= \rank[\mathbf G_\mathbf F|_W,\mathbf G_\mathbf I|_S]-\rank\mathbf G_\mathbf I|_S\\
	&= \rho_S.
\end{split}
\end{equation}
Since $\mathbf d_S$ is determined by $\mathbf x_S$, we have
\begin{equation}\label{eqn5}
	H_q(\mathbf y_W\mid\mathbf d_{V\setminus S}, \mathbf x_S)\le H_q(\mathbf y_W\mid\mathbf d_{V\setminus S}, \mathbf d_S)=0.
\end{equation}
Therefore,
\begin{equation*}
\begin{split}
	\rho_S &=H_q(\mathbf y_W\mid\mathbf x_S) \\
	&\le H_q(\mathbf y_W,\mathbf d_{V\setminus S}\mid\mathbf x_S)\\
	&=H_q(\mathbf d_{V\setminus S}\mid \mathbf x_S)+H_q(\mathbf y_W\mid\mathbf d_{V\setminus S},\mathbf x_S)\\
	&=H_q(\mathbf d_{V\setminus S}\mid \mathbf x_S)+0\\
	&\le H_q(\mathbf d_{V\setminus S})
	\le\sum_{v\in V\setminus S}H_q(\mathbf d_v)
	\le\sum_{v\in V\setminus S}\beta_v,
\end{split}
\end{equation*}
where the last inequality comes from the length of $\mathbf d_v$ is $\beta_v$. This proves~\eqref{eq:joint-rank}.

Now, we will prove \eqref{eq:joint-part}. Denote $\mathcal W=\col(\mathbf L_S\mathbf G_\mathbf F|_W)$ and $\mathcal A_j=\col(\mathbf L_S\mathbf G_\mathbf I|_{A_j})$ for each $j\in[m]$, and we have
\begin{equation}\label{eqn11}
	\mathcal W\cap \mathcal A_j \subseteq \mathcal Q = \sum_{i=1}^{m}(\mathcal W\cap \mathcal A_i) \subseteq \mathcal W.
\end{equation}
By the assumption \eqref{eqn3}, $\dim\mathcal Q=\kappa_{S,\Lambda}$. Since $\mathcal Q\subseteq \mathcal W$, there exists a $\alpha|W|\times\kappa_{S,\Lambda}$ matrix $\mathbf Q'$ over $\mathbb F_q$ such that $\mathcal Q$ is spanned by the column of
\begin{equation}\label{eqn10}
	\mathbf Q=\mathbf L_S\mathbf G_\mathbf F|_W\mathbf Q'.
\end{equation}
Suppose that $\mathbf m'\in\mathbb F_q^K$ such that $\mathbf x_S=\mathbf m'\mathbf G_\mathbf I|_S$.  
Since $\mathbf m$ is uniform over $\mathbb F_q^K$, conditioning on $\mathbf x_S$ makes $\mathbf m$ uniform over $\mathbf m'+\mathrm{row}(\mathbf L_S)$ by \eqref{eqn2}. Hence,
\begin{equation}\label{eqn:m'}
	\mathbf m=\mathbf m'+\mathbf z\mathbf L_S,
\end{equation}
where $\mathbf z$ is uniformly distributed over $\mathbb F_q^{r_S}$. This implies
\begin{equation}\label{eqn:yW}
\begin{split}
	\mathbf x_{A_j} &= \mathbf m'\mathbf G_\mathbf I|_{A_j} + \mathbf z\mathbf L_S\mathbf G_\mathbf I|_{A_j}, j\in[m],\\
	\mathbf y_W &= \mathbf m'\mathbf G_\mathbf F|_W + \mathbf z\mathbf L_S\mathbf G_\mathbf F|_W.
\end{split}
\end{equation}
By \eqref{eqn10}, we assume
\begin{equation}\label{eqn:c}
	\mathbf c = \mathbf y_W\mathbf Q'=\mathbf m'\mathbf G_\mathbf F|_W\mathbf Q'+ \mathbf z\mathbf Q
\end{equation}

For each fixed $\mathbf x_S$, fix a corresponding $\mathbf m'$. By \eqref{eqn:yW}, the read vectors from the nodes in $A_j$ are deterministic functions of $\mathbf z\mathbf L_S\mathbf G_\mathbf I|_{A_j}\in\mathrm{row}(\mathbf L_S\mathbf G_\mathbf I|_{A_j})$. Hence, let $g_j$ be a deterministic function for each $j\in[m]$ defined as
\begin{equation*}
\begin{split}
	g_j:\mathrm{row}(\mathbf L_S\mathbf G_\mathbf I|_{A_j}) &\to\mathbb F_q^{\sum_{v\in A_j}\beta_v} \\
	\mathbf z\mathbf L_S\mathbf G_\mathbf I|_{A_j} &\mapsto (f_v(\mathbf m'\mathbf G_\mathbf I|_{\{v\}} + \mathbf z\mathbf L_S\mathbf G_\mathbf I|_{\{v\}}))_{v\in A_j}.
\end{split}
\end{equation*}
Combining \eqref{eqn10}, \eqref{eqn11} with Lemma \ref{lem:common-information}, we have
\begin{equation}\label{eqn4}
\begin{split}
	&H_q(g_j(\mathbf z\mathbf L_S\mathbf G_\mathbf I|_{A_j})\mid\mathbf z\mathbf Q)\\
	&=H_q(g_j(\mathbf z\mathbf L_S\mathbf G_\mathbf I|_{A_j})\mid\mathbf z\mathbf L_S\mathbf G_\mathbf F|_W).
\end{split}
\end{equation} 
By the definition of $g_j$, we have
\begin{equation*}
	g_j(\mathbf z\mathbf L_S\mathbf G_\mathbf I|_{A_j})=(f_v(\mathbf x_v))_{v\in A_j}=\mathbf d_{A_j}.
\end{equation*}
Then, \eqref{eqn4} is equivalent to
\begin{equation*}
	H_q(\mathbf d_{A_j}\mid\mathbf z\mathbf Q)
	=H_q(\mathbf d_{A_j}\mid\mathbf z\mathbf L_S\mathbf G_\mathbf F|_W).
\end{equation*}
Combining with \eqref{eqn:yW} and \eqref{eqn:c}, for each fixed $\mathbf x_S$ and a corresponding constant $\mathbf m'$, we have
\begin{equation}\label{eqn8}
	H_q(\mathbf d_{A_j}\mid\mathbf c, \mathbf x_S) = H_q(\mathbf d_{A_j}\mid \mathbf y_W,\mathbf x_S).
\end{equation}
In fact, if chose another $\mathbf m''$ such that $\mathbf x_S=\mathbf m''\mathbf G_\mathbf I|_S$, then $\mathbf m'-\mathbf m''\in\mathrm{row}(\mathbf L_S)$. There exists $\mathbf z_0\in\mathbb F_q^{r_S}$ such that $\mathbf m''=\mathbf m'+\mathbf z_0\mathbf L_S$. By \eqref{eqn:m'}, $\mathbf m=\mathbf m''+(\mathbf z-\mathbf z_0)\mathbf L_S$. Since $\mathbf z$ is uniformly distributed over $\mathbb F_q^{r_S}$, then $\mathbf z-\mathbf z_0$ is also uniformly distributed over $\mathbb F_q^{r_S}$. Thus, \eqref{eqn8} also holds for $\mathbf m''$.

Denote $e=H_q(\mathbf d_{V\setminus S}\mid\mathbf y_W,\mathbf x_S)$. Summing \eqref{eqn8} over $j\in[m]$, we have the upper bound
\begin{equation*}
\begin{split}
	\sum_{i=1}^{m}H_q(\mathbf d_{A_i}\mid\mathbf c, \mathbf x_S)
	&= \sum_{i=1}^{m}H_q(\mathbf d_{A_i}\mid \mathbf y_W,\mathbf x_S)\\
	&\le \sum_{i=1}^{m}H_q(\mathbf d_{V\setminus S}\mid \mathbf y_W,\mathbf x_S)\\
	&=me,
\end{split}
\end{equation*}
where the inequality comes from $A_i\subseteq V\setminus S$ for $i\in[m]$. The lower bound is
\begin{equation*}
\begin{split}
	me&\ge\sum_{i=1}^{m}H_q(\mathbf d_{A_i}\mid\mathbf c, \mathbf x_S)\\
	&\ge H_q(\mathbf d_{V\setminus S}\mid \mathbf c,\mathbf x_S)\\
	&\overset{(a)}{=}H_q(\mathbf d_{V\setminus S}\mid\mathbf c,\mathbf x_S)+H_q(\mathbf y_W\mid \mathbf d_{V\setminus S},\mathbf c,\mathbf x_S)\\
	&= H_q(\mathbf y_W,\mathbf d_{V\setminus S}\mid\mathbf c,\mathbf x_S)\\
	&=H_q(\mathbf y_W\mid\mathbf c,\mathbf x_S)+H_q(\vect d_{V\setminus S}\mid\vect y_W,\mathbf c,\vect x_S)\\
	&\overset{(b)}{=}H_q(\mathbf y_W\mid\mathbf c,\mathbf x_S)+H_q(\vect d_{V\setminus S}\mid\vect y_W,\vect x_S)\\
	&\overset{(c)}{=}(\rho_S-\kappa_{S,\Lambda})+e,
\end{split}
\end{equation*}
where $(a)$ comes from \eqref{eqn5}, $(b)$ holds by $\mathbf c=\mathbf y_W\mathbf Q'$, and $(c)$ comes from \eqref{eqn9}, $H_q(\mathbf y_W\mid\mathbf c,\mathbf x_S)=H_q(\mathbf y_W,\mathbf c\mid\mathbf x_S)-H_q(\mathbf c\mid\mathbf x_S)=H_q(\mathbf y_W\mid\mathbf x_S)-H_q(\mathbf c\mid\mathbf x_S)$, and $H_q(\mathbf c\mid\mathbf x_S)=H_q(\mathbf z\mathbf Q)=\rank\mathbf Q=\dim\mathcal Q=\kappa_{S,\Lambda}$ by Lemma \ref{lem:rank=Hq}. Therefore, $e\ge(\rho_S-\kappa_{S,\Lambda})/(m-1)$.

Finally, since $H_q(\mathbf d_v)\le\beta_v$ by $\mathbf d_v\in\mathbb F_q^{\beta_v}$ and $H_q(\mathbf d_v)\le H_q(\mathbf x_v)=\rank\mathbf G_\mathrm I|_{\{v\}}$ by $\mathbf d_v=f_v(\mathbf x_v)$ and Lemma \ref{lem:rank=Hq}, we have $\min\{\beta_v,\rank\mathbf G_\mathbf I|_{\{v\}}\} \ge H_q(\mathbf d_v)$. Summing over $v\in V\setminus S$ and combining
\begin{equation*}
\begin{split}
	\sum_{v\in V\setminus S}H_q(\mathbf d_v) 
	&\ge H_q(\mathbf d_{V\setminus S})
	\ge H_q(\mathbf d_{V\setminus S}\mid\mathbf x_S) \\
	&= H_q(\mathbf d_{V\setminus S}\mid\mathbf x_S) + H_q(\mathbf y_W\mid\mathbf d_{V\setminus S}, \mathbf x_S)\\
	&= H_q(\mathbf d_{V\setminus S},\mathbf y_W\mid\mathbf x_S) \\
	&= H_q(\mathbf y_W\mid \mathbf x_S) + H_q(\vect d_{V\setminus S}\mid\vect y_W,\vect x_S)\\ 
	&= \rho_S+ e
	\ge \rho_S+ \frac{\rho_S-\kappa_{S,\Lambda}}{m-1},
\end{split}
\end{equation*}
we have \eqref{eq:joint-part} since $\min\{\beta_v,\rank\mathbf G_\mathbf I|_{\{v\}}\}$ is an integer.
\end{proof}

Theorem \ref{thm:joint-target} gives the following basic optimization problem for the lower bound on read bandwidth. 
\begin{corollary}
	Let $(\mathcal C_\mathbf I,\mathcal C_\mathbf F,\sigma)\in(\mathcal C_\mathbf I,\mathcal C_\mathbf F,U)$ be a convertible code. Then, the read bandwidth $\gamma_R$ is lower bounded by the minimum objective value $\Delta$ of following optimization problem:
	\begin{equation}\label{optimization1}
\begin{split}
	\text{Minimize} &\quad \Delta=\sum_{v\in V}\beta_v \\
	\text{Subject to} &\quad  \text{inequalities \eqref{eq:joint-rank}, \eqref{eq:joint-part}},\\
	&\quad \text{all } S\subseteq V, \text{ all partitions } \Lambda \text{ in Theorem \ref{thm:joint-target}}, \\
	&\quad \beta_v\in[0,\alpha], \text{ for all } v\in V.
\end{split}
\end{equation}
\end{corollary}
The restriction $\beta_v\in[0,\alpha]$ in \eqref{optimization1} comes from the fact that the total $\alpha$ subsymbols in the node $v$ are sufficient to generate the packet $\mathbf d_v$. Therefore, the minimum objective value $\Delta$ of \eqref{optimization1} provides a lower bound on read bandwidth $\gamma_R$, which further gives a lower bound on total bandwidth $\gamma=\gamma_R+\gamma_W\ge\Delta+\alpha|W|$ by \eqref{total bandwidth} with the fixed number of written nodes.


\subsection{Particular optimization problem}

We first present a most basic optimization problem which only corresponding to the rank of generator matrices of initial and final codes showed in \eqref{eqn:rank}.
\begin{proposition}[Rank-based bound]\label{prop:rank}
Let $(\mathcal C_\mathbf I,\mathcal C_\mathbf F,\sigma)\in(\mathcal C_\mathbf I,\mathcal C_\mathbf F,U)$ be a convertible code. Then, the read bandwidth $\gamma_R$ is lower bounded by the minimum objective value $\Delta_{\rank}$ of following optimization problem: 
\begin{equation*}
\begin{split}
	\text{Minimize} &\quad \Delta_{\rank}=\sum_{v\in V}\beta_v \\
	\text{Subject to} &\quad  \sum_{i\in V\setminus S}\beta_i\ge \rho_S,
	\quad \text{all } S\subseteq V, \\
	&\quad \beta_v\in[0,\alpha] \text{ for all } v\in V.
\end{split}
\end{equation*}
\end{proposition}

\begin{proof}
The conclusion directly comes from Theorem \ref{thm:joint-target}.
\end{proof}

We can further improve the optimization problem in Proposition \ref{prop:rank} by  the perspective of partitioning in Theorem \ref{thm:joint-target}.
\begin{proposition}[Partition-based bound]\label{prop2}
Let $(\mathcal C_\mathbf I,\mathcal C_\mathbf F,\sigma)\in(\mathcal C_\mathbf I,\mathcal C_\mathbf F,U)$ be a convertible code. Then, the read bandwidth $\gamma_R$ is lower bounded by the minimum objective value $\Delta_{\mathrm{part}}$ of following optimization problem:
\begin{equation*}
\begin{split}
	\text{Minimize} &\quad \Delta_{\mathrm{part}}=\sum_{v\in V}\beta_v \\
	\text{Subject to} &\quad \sum_{i\in V\setminus S}\beta_i\ge \left\lceil\rho_S+\frac{\rho_S-\kappa_{S,\Lambda}}{m-1}\right\rceil \text{ if } |V\setminus S|\ge 2, \\
	&\quad \sum_{i\in V\setminus S}\beta_i\ge \rho_S \text{ if } |V\setminus S|<2,\\
	&\quad \text{all } S\subseteq V, \text{ all partitions } \Lambda \text{ in Theorem \ref{thm:joint-target}}, \\
	&\quad \beta_v\in [0,\alpha] \text{ for all } v\in V.
\end{split}
\end{equation*}
\end{proposition}
\begin{proof}
	On the one hand, the restriction for the case $|V\setminus S|<2$ satisfies \eqref{eq:joint-rank}. On the other hand, the restriction for the case $|V\setminus S|\ge 2$ holds by \eqref{eq:joint-part}. Hence, the conclusion holds by Theorem \ref{thm:joint-target}.
\end{proof}

In fact, the lower bound in Proposition \ref{prop2} is at least as strong as that in Proposition \ref{prop:rank}.

\begin{theorem}\label{thm:main}
Let $(\mathcal C_\mathbf I,\mathcal C_\mathbf F,\sigma)\in(\mathcal C_\mathbf I,\mathcal C_\mathbf F,U)$ be a convertible code. Then, $\Delta_{\mathrm{part}}\ge\Delta_{\rank}$.
\end{theorem}

\begin{proof}
	It is sufficient to prove, for $|V\setminus S|\ge 2$, 
	\begin{equation*}
		\left\lceil\rho_S+\frac{\rho_S-\kappa_{S,\Lambda}}{m-1}\right\rceil\ge\rho_S.
	\end{equation*} 
	Same as \eqref{eqn:m'}, suppose that $\mathbf m'\in\mathbb F_q^K$ such that $\mathbf x_S=\mathbf m'\mathbf G_\mathbf I|_S$. Then, conditioning on $\mathbf x_S$, the message vector $\mathbf m$ is uniform over $\mathbf m'+\mathrm{row}(\mathbf L_S)$. Hence,
	\begin{equation*}
	\begin{split}
		\kappa_{S,\Lambda} 
		&\overset{(a)}{\le} \dim(\col(\mathbf L_S\mathbf G_\mathbf F|_W))
		=\rank(\mathbf L_S\mathbf G_\mathbf F|_W)\\
		&\overset{(b)}{=}H_q(\mathbf z\mathbf L_S\mathbf G_\mathbf F|_W)
		\overset{(c)}{=}H_q(\mathbf y_W\mid\mathbf x_S)\\
		&\overset{(d)}{=}\rho_S,
	\end{split}
	\end{equation*}
	where $(a)$ comes from \eqref{eqn3}, $(b)$ holds by Lemma \ref{lem:rank=Hq}, $(c)$ holds by \eqref{eqn:yW}, and $(d)$ holds by \eqref{eqn9}. Therefore, $\kappa_{S,\Lambda}\le\rho_S$, together with $m\ge 2$, we have
	\begin{equation*}
		\left\lceil\rho_S+\frac{\rho_S-\kappa_{S,\Lambda}}{m-1}\right\rceil
		\ge\rho_S+\frac{\rho_S-\kappa_{S,\Lambda}}{m-1}
		\ge\rho_S.
	\end{equation*}
	This completes the proof.
\end{proof}

Note that even if the optimization problems in Propositions \ref{prop:rank} and \ref{prop2} give the minimum objective values $\Delta_{\rank}$ and $\Delta_{\mathrm{part}}$, the corresponding concrete read bandwidth optimal constructions could not exist. At the end of this subsection, we apply Proposition \ref{prop:rank} to scalar code, i.e., $\alpha=1$, which shows that there exists read bandwidth optimal constructions for Proposition \ref{prop:rank}.

\begin{corollary}\label{cor:scalar}
Let $(\mathcal C_\mathbf I,\mathcal C_\mathbf F,\sigma)\in(\mathcal C_\mathbf I,\mathcal C_\mathbf F,U)$ be a convertible code with $\alpha=1$. Then, $\Delta_{\mathrm{part}}=\Delta_{\rank}$.
\end{corollary}

\begin{proof}
Let $\Delta_{\rank}=\sum_{v\in V}\beta_v$ be the minimum objective value in Proposition~\ref{prop:rank}. In what follows, we construct a reading scheme for the given conversion map $\sigma$ from $\mathcal C_\mathbf I$ to $\mathcal C_\mathbf F$.  Define $R= \{v\in V : \beta_v=1\}$. Then, $\Delta_{\mathrm{rank}} = |R|$ and the restriction in Proposition \ref{prop:rank} implies that
\begin{equation*}
	0=\sum_{i\in V\setminus R}\beta_i\ge\rho_R.
\end{equation*}
According to \eqref{eqn9}, we have $0\le H_q(\mathbf y_W\mid\mathbf x_R)=\rho_R\le0$. Thus, we can set that the conversion procedure (or map) $\sigma$ reads $\mathbf x_R$ to generate $\mathbf y_W$, i.e., the read bandwidth of this concrete construction is $\gamma_R=|R|$ since $\alpha=1$. Hence,
\begin{equation*}
	\gamma_R=|R|=\sum_{v\in V}\beta_v=\Delta_{\rank}.
\end{equation*}
Note that the above concrete construction must satisfy Proposition \ref{prop2}, then $\gamma_R\ge\Delta_{\mathrm{part}}$. By Theorem \ref{thm:main}, we have $\Delta_{\rank} = \gamma_R \ge \Delta_{\mathrm{part}} \ge \Delta_{\rank}$, which completes the proof.
\end{proof}

\subsection{Toy example for general conversion.}
Corollary \ref{cor:scalar} shows that $\Delta_{\mathrm{part}}=\Delta_{\rank}$ when $\alpha=1$. In fact, this equality could hold for general packetization $\alpha$. The following example shows that both bounds can be attained for every $\alpha\ge1$.
\begin{example}[Convertible code with $\lambda_I=2$ and $\lambda_F=3$]\label{ex:mixed-spc}
For any finite field $\mathbb F_q$ and positive integer number $\alpha$, let $\mathcal C_{I_1}$ and $\mathcal C_{I_2}$ be two $(4,3,\alpha)_q$ initial single parity-check codes defined as
\begin{equation*}
\begin{split}
	\mathcal C_{I_1} &= \{ (a,b,c,a+b+c) : a,b,c\in\mathbb F_q^\alpha \},\\
	\mathcal C_{I_2} &= \{ (d,e,f,d+e+f) : d,e,f\in\mathbb F_q^\alpha \}.
\end{split}
\end{equation*}
Then, $\mathcal C_\mathbf I=\mathcal C_{I_1}\times \mathcal C_{I_2}$. Let $p_1=a+b+c$ and $p_2=d+e+f$. Define the conversion map $\sigma:\mathcal C_\mathbf I\to\mathcal C_\mathbf F$ as $\sigma((a,b,c,p_1),(d,e,f,p_2))=((a,b,a+b),(c,d,c+d),(e,f,e+f))$. The final codes are defined as
\begin{equation*}
\begin{split}
	\mathcal C_{F_1} &= \{ (a,b,a+b) : a,b\in\mathbb F_q^\alpha \},\\
	\mathcal C_{F_2} &= \{ (c,d,c+d) : c,d\in\mathbb F_q^\alpha \},\\
	\mathcal C_{F_3} &= \{ (e,f,e+f) : e,f\in\mathbb F_q^\alpha \}.
\end{split}	
\end{equation*}
Thus, $\mathcal C_\mathbf F=\mathcal C_{F_1}\times\mathcal C_{F_2}\times\mathcal C_{F_3}$. Let $V_1$ and $V_2$ be the node sets of $\mathcal C_{I_1}$ and $\mathcal C_{I_2}$ respectively, and denote
\begin{equation*}
\begin{split}
	\mathbf x &= (a,b,c,a+b+c,d,e,f,d+e+f), \\
	\mathbf y_W &= (a+b,c+d,e+f).
\end{split}
\end{equation*}
According to \eqref{eqn9}, we have
\begin{equation*}
\begin{split}
	\rho_{V_1} &= H_q(\mathbf y_W\mid\mathbf x_{V_1})\\
	&= H_q(a+b,c+d,e+f\mid a,b,c)\\
	&= H_q(d,e+f\mid a,b,c)\\
	&= 2\alpha.
\end{split}
\end{equation*}
Similarly, $\rho_{V_2}=2\alpha$. By Theorem \ref{thm:joint-target}, 
\begin{equation*}
	\sum_{v\in V_1}\beta_v\ge2\alpha,\ \sum_{v\in V_2}\beta_v\ge2\alpha.
\end{equation*}
Since $V_1\cap V_2=\varnothing$ and $V_1\cup V_2=V$, together with Proposition \ref{prop:rank}, we have
\begin{equation*}
	\gamma_R\ge\Delta_{\rank}\ge4\alpha.
\end{equation*}
Note that reading $c,p_1$ from $\mathcal C_{I_1}$ and $d,p_2$ from $\mathcal C_{I_2}$ can generate $\mathbf y_W$ since $a+b=p_1-c, c+d=c+d, e+f=p_2-d$. Hence, the read bandwidth is $\gamma_R=4\alpha$. Moreover, $\gamma_R=\Delta_{\rank}=\Delta_{\mathrm{part}}$ by Theorem \ref{thm:main} and $\Delta_{\rank}=\gamma_R\ge\Delta_{\mathrm{part}}$.
\end{example}

\section{Block Generalized Weights}

In order to reduce the complexity of the optimization problem from Proposition \ref{prop:rank}, in this section, we will select particular subsets $S$ such that the lower bound on $\rho_S$ can be captured by the block generalized Hamming weights (BGHWs).

\subsection{Block generalized Hamming weights}
 
For any $(n,k,\alpha)_q$ linear code $\mathcal C$, we consider the Hamming weight over nodes rather than subsymbols. For a codeword $\mathbf c=(\mathbf c_1,\mathbf c_2,\dots,\mathbf c_n)\in\mathcal C\subseteq(\mathbb F_q^\alpha)^n$, define the \textit{block support} of the codeword $\mathbf c$ as
\begin{equation*}
	\supp(\mathbf c)\triangleq\{i\in[n]:\mathbf c_i\ne\mathbf0\}.
\end{equation*}
For any linear subcode $\mathcal D\subseteq\mathcal C$, define the block support of the code $\mathcal D$ as
\begin{equation*}
	\supp(\mathcal D)\triangleq\bigcup_{\mathbf c\in\mathcal D}\supp(\mathbf c).
\end{equation*}
Then, the \textit{$\ell$-th block generalized Hamming weight} (BGHW) of an $(n,k,\alpha)_q$ linear code $\mathcal C$ is defined as
\begin{equation}\label{def:bghw}
    d_\ell^{\mathrm{blk}}(\mathcal C)
    \triangleq \min_{\substack{\mathcal D\subseteq\mathcal C\\ \dim\mathcal D=\ell}} |\supp(\mathcal D)|,\
    1\le \ell\le\alpha k.
\end{equation}
For convenience, set $d_0^{\mathrm{blk}}(\mathcal C)=0$.

Let $V$ index all nodes in $\mathcal C$. For a node subset $S\subseteq V$, define the shortened code of $\mathcal C$ on coordinate set $S$ as
\begin{equation*}
    \mathcal C(S) \triangleq \{\mathbf c\in\mathcal C:\mathbf c_S=\mathbf0\}.
\end{equation*}
We define the parameter $k_{\mathcal C}(\ell)$ to capture the maximum dimension of all shortened codes $\mathcal C(S)$ satisfying $|V\setminus S|\le\ell$ for given integer $\ell$, i.e., for $0\le\ell\le n$, define
\begin{equation}\label{def:kcl}
    k_{\mathcal C}(\ell)
    \triangleq \max_{\substack{S\subseteq V\\ |V\setminus S|\le \ell}} \dim\mathcal C(S).
\end{equation}

In fact, the BGHWs can describe the parameter $k_\mathcal C(\ell)$ as follows.
\begin{lemma}\label{lem:kc}
	Let $\mathcal C$ be an $(n,k,\alpha)_q$ linear code. For any integer $\ell$ with $0\le\ell\le n$, the parameter $k_\mathcal C(\ell)$ satisfies
	\begin{equation*}
		k_{\mathcal C}(\ell) =\max\{t:d_t^{\mathrm{blk}}(\mathcal C)\le \ell\}.
	\end{equation*}
\end{lemma}

\begin{proof}
	Denote $m(\ell)=\max\{t:d_t^{\mathrm{blk}}(\mathcal C)\le \ell\}$. On the one hand, we claim $k_{\mathcal C}(\ell)\ge m(\ell)$. For an arbitrary element $t_0\in\{t:d_t^{\mathrm{blk}}(\mathcal C)\le \ell\}$, we have $d_{t_0}^{\mathrm{blk}}(\mathcal C)\le\ell$. By \eqref{def:bghw}, there exists a subcode $\mathcal D\subseteq\mathcal C$ with dimension $t_0$ such that
	\begin{equation}\label{eqn12}
		|\supp(\mathcal D)|\le\ell.
	\end{equation}
	Let $S=V\setminus\supp(\mathcal D)$. Since $\mathcal C(S)$ is collection of all codewords in $\mathcal C$ supported on $V\setminus S=\supp(\mathcal D)$, we have $\mathcal D\subseteq\mathcal C(S)$. Hence,
	\begin{equation*}
		k_\mathcal C(\ell) \ge \dim\mathcal C(S) \ge \dim\mathcal D=t_0,
	\end{equation*}
	where the first inequality holds by \eqref{def:kcl}, \eqref{eqn12} and $|V\setminus S|\le\ell$. Therefore, by arbitrary $t_0$,
	\begin{equation}\label{eqn13}
		k_\mathcal C(\ell) \ge m(\ell).
	\end{equation}

	On the other hand, we claim $k_\mathcal C(\ell)\le m(\ell)$. Suppose that $k_\mathcal C(\ell)= t_0$. By \eqref{def:kcl}, there exists a subset $S\subseteq V$ with $|V\setminus S|\le \ell$ such that $\dim\mathcal C(S)=t_0$. Let $\mathcal D=\mathcal C(S)\subseteq \mathcal C$. Then,
	\begin{equation*}
		\supp(\mathcal D) = \supp(\mathcal C(S)) \subseteq V\setminus S.
	\end{equation*}
	Since $\mathcal D\subseteq\mathcal C$ and $\dim D=t_0$, we have
	\begin{equation*}
		d_{t_0}^{\mathrm{blk}}(\mathcal C) \le |\supp(\mathcal D)| \le |V\setminus S| \le \ell.
	\end{equation*}
	Hence, $k_\mathcal C(\ell)=t_0\in \{t:d_t^{\mathrm{blk}}(\mathcal C)\le \ell\}$. Therefore,
	\begin{equation}\label{eqn14}
		k_\mathcal C(\ell)\le m(\ell).
	\end{equation}

The conclusion comes from \eqref{eqn13} and \eqref{eqn14}.
\end{proof}

\subsection{Optimization problems via BGHWs}

In Section \ref{sec:universal}, $\rho_S$ is defined by the entropy of $\mathbf y_W$ conditioning on $\mathbf x_S$ showed in \eqref{eqn9}. Since $\lambda_I$ initial codes and $\lambda_F$ final codes share the same message vectors $\mathbf m$, conditioning on initial codes imposes linear constraints on the message space. For the particular subsets considered below, these constraints can be analyzed using shortened subcodes of the final code. According to this inspiration, we use $k_\mathcal C(\ell)$ to capture the impact of $S$ on $\mathcal C_\mathbf F$, which gives a lower bound on $\rho_S$ in following Proposition \ref{prop:erasure}.

For ease of notation, denote $J^c=[\lambda_I]\setminus J$ for any $J\subseteq[\lambda_I]$. Then, we set
\begin{equation*}
	K_J = \sum_{i\in J}\alpha k_{I_i},\ U_J = \bigsqcup_{i\in J}U_i,\ P_J=\bigsqcup_{i\in J}P_i,\ V_J=\bigsqcup_{i\in J}V_i,
\end{equation*}
and, for message vector $\mathbf m=(\mathbf m_1,\dots,\mathbf m_{\lambda_I})\in\mathbb F_q^K$, set
\begin{equation}\label{def:CFJ}
	\mathcal C_\mathbf F^J = \{ \mathbf m\mathbf G_\mathbf F : \mathbf m\in\mathbb F_q^{K}, \mathbf m_i=\mathbf0, i\in J^c \}.
\end{equation}
Moreover, for any subset $E_i\subseteq U_i,i\in[\lambda_I]$, define
\begin{equation*}
	E_J=\bigsqcup_{i\in J}E_i.
\end{equation*}

\begin{proposition}\label{prop:erasure}
Let $(\mathcal C_\mathbf I,\mathcal C_\mathbf F,\sigma)\in(\mathcal C_\mathbf I,\mathcal C_\mathbf F,U)$ be a convertible code. Then, the read bandwidth $\gamma_R$ is lower bounded by the minimum objective value $\Delta_{\mathrm{GHW}}$ of the following optimization problem:
\begin{equation*}
\begin{split}
	\text{Minimize} &\quad \Delta_{\mathrm{GHW}}=\sum_{v\in V}\beta_v \\
	\text{Subject to} &\quad \sum_{i\in E_J\sqcup P_J}\beta_i\ge K_J-k_{\mathcal C_\mathbf F^J}(|E_J|)-\alpha|U_J\setminus E_J|,  \\
	&\quad \text{all } J\subseteq[\lambda_I],\ \text{all } E_i\subseteq U_i \text{ for } i\in J, \\
	&\quad \beta_v\in[0,\alpha] \text{ for all } v\in V.
\end{split}
\end{equation*}
\end{proposition}

\begin{proof}
It is sufficient to select a particular subset $S\subseteq V$ in Proposition \ref{prop:rank} such that the restriction $\sum_{i\in V\setminus S}\beta_i\ge\rho_S$ in Proposition \ref{prop:rank} can degenerate to the restriction in Proposition \ref{prop:erasure}.

For any subset $J\subseteq[\lambda_I]$ and any subsets $E_i\subseteq U_i$ for $i\in J$, let
\begin{equation*}
	S = V_{J^c} \sqcup (U_J\setminus E_J).
\end{equation*}
By $V_i=U_i\sqcup P_i$ for $i\in[\lambda_I]$, we have
\begin{equation*}
	V\setminus S = V_J\setminus(U_J\setminus E_J) = P_J\sqcup E_J.
\end{equation*}
According to Proposition \ref{prop:rank},
\begin{equation}\label{eqn15}
	\sum_{i\in V\setminus S}\beta_i = \sum_{i\in P_J\sqcup E_J}\beta_i \ge \rho_S.
\end{equation}
Denote $\mathbf m_{J^c}=(\mathbf m_i)_{i\in J^c}$ for any message vector $\mathbf m$, and $T=(W\sqcup U)\setminus E_J$. Recall \eqref{eqn9},
\begin{equation*}
\begin{split}
	\rho_S &= H_q(\mathbf y_W\mid\mathbf x_S)\\
	&= H_q(\mathbf y_W\mid(\mathbf m_i\mathbf G_{I_i})_{i\in J^c},\mathbf x_{U_J\setminus E_J})\\
	&\overset{(a)}{=} H_q(\mathbf y_W\mid\mathbf m_{J^c},\mathbf x_{U_J\setminus E_J})\\
	&= H_q(\mathbf y_W,\mathbf x_{U_J\setminus E_J}\mid\mathbf m_{J^c})-H_q(\mathbf x_{U_J\setminus E_J}\mid\mathbf m_{J^c})\\
	&\overset{(b)}{=}H_q(\mathbf y_W,\mathbf y_{U_J\setminus E_J}\mid\mathbf m_{J^c})-H_q(\mathbf x_{U_J\setminus E_J}\mid\mathbf m_{J^c})\\
	&\overset{(c)}{=}H_q(\mathbf y_W,\mathbf y_{U_J\setminus E_J},\mathbf y_{U_{J^c}}\mid\mathbf m_{J^c})-H_q(\mathbf x_{U_J\setminus E_J}\mid\mathbf m_{J^c})\\
	&= H_q(\mathbf y_{T}\mid\mathbf x_{V_{J^c}})-H_q(\mathbf x_{U_J\setminus E_J}\mid\mathbf m_{J^c})\\
	&\ge H_q(\mathbf y_{T},\mathbf x_{V_{J^c}})-H_q(\mathbf x_{V_{J^c}})-H_q(\mathbf x_{U_J\setminus E_J})\\
	&\overset{(d)}{=} \rank[\mathbf G_\mathbf F|_{T},\mathbf G_\mathbf I|_{V_{J^c}}] - \rank \mathbf G_\mathbf I|_{V_{J^c}} - H_q(\mathbf x_{U_J\setminus E_J})
\end{split}
\end{equation*}
where $(a)$ holds by $H_q(\mathbf m_i\mathbf G_{I_i}\mid\mathbf m_i)=0$ and $H_q(\mathbf m_i\mid\mathbf m_i\mathbf G_{I_i})=0$ since $\mathbf G_{I_i}$ is row full rank for $i\in[\lambda_I]$, 
$(b)$ comes from $\mathbf x_U=\mathbf y_U$, 
$(c)$ comes from $\mathbf y_{U_{J^c}}=\mathbf x_{U_{J^c}}$ and $H_q(\mathbf x_{U_{J^c}}\mid\mathbf m_{J^c})=0$, 
$(d)$ holds by Lemma \ref{lem:rank=Hq}.

Reorder the rows of $\mathbf G_\mathbf I$ and $\mathbf G_\mathbf F$ corresponding to $J$ and $J^c$, and reorder the corresponding column blocks of $\mathbf G_\mathbf I$ such that
\begin{equation*}
	\mathbf G_\mathbf I = \begin{pmatrix}
		\mathrm{diag}((\mathbf G_{I_i})_{i\in J}) & \mathbf0\\
		\mathbf0 & \mathrm{diag}((\mathbf G_{I_i})_{i\in J^c})
	\end{pmatrix},\
	\mathbf G_\mathbf F = \begin{pmatrix}
		\mathbf G_\mathbf F^J \\
		\mathbf G_\mathbf F^{J^c}
	\end{pmatrix}.
\end{equation*}
Then, we have
\begin{equation*}
	[\mathbf G_\mathbf F|_{T},\mathbf G_\mathbf I|_{V_{J^c}}]
	= \begin{pmatrix}
		\mathbf G_\mathbf F^J|_T & \mathbf0 \\
		\mathbf G_\mathbf F^{J^c}|_T & \mathrm{diag}((\mathbf G_{I_i})_{i\in J^c})
	\end{pmatrix},
\end{equation*}
which implies
\begin{equation*}
	\rank[\mathbf G_\mathbf F|_{T},\mathbf G_\mathbf I|_{V_{J^c}}] - \rank \mathbf G_\mathbf I|_{V_{J^c}} = \rank\mathbf G_\mathbf F^J|_T.
\end{equation*}
Since $\mathbf G_\mathbf F^J$ is a generator matrix of $\mathcal C_F^J$, we have
\begin{equation*}
	\rank\mathbf G_\mathbf F^J|_T = K_J-\dim\mathcal C_\mathbf F^J(T). 
\end{equation*}
Hence, $\rho_S$ is lower bounded by
\begin{equation*}
\begin{split}
	\rho_S &\ge K_J-\dim\mathcal C_\mathbf F^J(T)- H_q(\mathbf x_{U_J\setminus E_J})\\
	&\overset{(a)}{\ge} K_J-k_{\mathcal C_\mathbf F^J}(|E_J|)-\alpha|U_J\setminus E_J|,
\end{split}
\end{equation*}
where $(a)$ holds by $k_{\mathcal C_\mathbf F^J}(|E_J|)\ge \dim\mathcal C_\mathbf F^J(T)$.
\end{proof}

Proposition \ref{prop:erasure} is obtained by selecting particular subsets $S$ in Proposition \ref{prop:rank} and replacing the value of $\rho_S$ with a lower bound given by BGHWs. Thus, the optimal solution of Proposition \ref{prop:rank} also satisfies the restrictions in Proposition \ref{prop:erasure}, which implies the following conclusion.
\begin{theorem}\label{thm1}
Let $(\mathcal C_\mathbf I,\mathcal C_\mathbf F,\sigma)\in(\mathcal C_\mathbf I,\mathcal C_\mathbf F,U)$ be a convertible code. Then, $\Delta_{\rank}\ge\Delta_{\mathrm{GHW}}$.
\end{theorem}

Proposition \ref{prop:erasure} gives a constraint for every choice of $E_i\subseteq U_i$. We next average these constraints over all $E_i$ of the same size. For convenience, define $\frac{0}{0}=0$.

\begin{proposition}\label{cor:ghw}
Let $(\mathcal C_\mathbf I,\mathcal C_\mathbf F,\sigma)\in(\mathcal C_\mathbf I,\mathcal C_\mathbf F,U)$ be a convertible code. Then, the read bandwidth $\gamma_R$ is lower bounded by the minimum objective value $\Delta_{\mathrm{avg}}$ of the following optimization problem:
\begin{equation*}
\begin{split}
	\text{Minimize} &\quad \Delta_{\mathrm{avg}}=\sum_{v\in V}\beta_v \\
	\text{Subject to} &\quad\sum_{i\in J} \left( \frac{|E_i|}{|U_i|}\sum_{v\in U_i}\beta_v+\sum_{v\in P_i}\beta_v \right) \\
    &\quad\ge K_J -\sum_{i\in J}k_{\mathcal C_F^J} (|E_i|) -\alpha|U_J\setminus E_J|,\\
	&\quad \text{all } J\subseteq[\lambda_I],\ \text{all } E_i\subseteq U_i \text{ for } i\in J, \\
	&\quad \beta_v\in[0,\alpha] \text{ for all } v\in V.
\end{split}
\end{equation*}
\end{proposition}

\begin{proof}
Denote $f_J(|E_J|)=K_J -k_{\mathcal C_F^J} (|E_J|) -\alpha|U_J\setminus E_J|$. For any fixed $e_i,i\in J$ with $0\le e_i\le|U_i|$, there are $\binom{|U_i|}{e_i}$ choices of subsets $E_i\subseteq U_i$ with $|E_i|=e_i$. If $e_i=0$, then $E_i=\varnothing$, and the desired inequality follows directly from Proposition~\ref{prop:erasure}. Hence, we assume $1\le e_i\le|U_i|$. Then, summing over all $E_{i_0}\subseteq U_{i_0}$ with $|E_{i_0}|=e_{i_0}$ for some $i_0\in J$, the restriction of Proposition \ref{prop:erasure} setting $J=\{i_0\}$ implies that
\begin{equation*}
	\sum_{\substack{E_{i_0}\subseteq U_{i_0}\\ |E_{i_0}|=e_{i_0}}}\sum_{v\in E_{i_0}}\beta_v+\binom{|U_{i_0}|}{e_{i_0}}\sum_{v\in P_{i_0}}\beta_v \ge \binom{|U_{i_0}|}{e_{i_0}}f_{\{i_0\}}(|E_{i_0}|).
\end{equation*}
Therefore, we have
\begin{equation*}
\begin{split}
	&\frac{1}{\binom{|U_{i_0}|}{e_{i_0}}} \sum_{\substack{E_{i_0}\subseteq U_{i_0}\\ |E_{i_0}|=e_{i_0}}}\sum_{v\in E_{i_0}}\beta_v+\sum_{v\in P_{i_0}}\beta_v \\
	&=\frac{1}{\binom{|U_{i_0}|}{e_{i_0}}} \cdot \binom{|U_{i_0}|-1}{e_{i_0}-1}\sum_{v\in U_{i_0}}\beta_v +\sum_{v\in P_{i_0}}\beta_v \\
	&= \frac{|E_{i_0}|}{|U_{i_0}|} \sum_{v\in U_{i_0}}\beta_v +\sum_{v\in P_{i_0}}\beta_v
	\ge f_{\{i_0\}}(|E_{i_0}|).
\end{split}
\end{equation*}
Hence, for general $J$ and summing over all $i\in J$, the sizes $\beta_v,v\in V$ of read vector satisfy 
\begin{equation*}
	\sum_{i\in J} \left( \frac{|E_i|}{|U_i|}\sum_{v\in U_i}\beta_v+\sum_{v\in P_i}\beta_v \right)
	\ge \sum_{i\in J}f_{\{i\}}(|E_i|).
\end{equation*}
Combining with $k_{\mathcal C_\mathbf F^{(i)}}(\ell)\le k_{\mathcal C_\mathbf F^J}(\ell)$ since $\mathcal C_\mathbf F^{(i)}\subseteq\mathcal C_\mathbf F^J$ , we complete the proof.
\end{proof}

The proof of Proposition \ref{cor:ghw} directly shows the following conclusion.
\begin{theorem}\label{thm:ghw}
Let $(\mathcal C_\mathbf I,\mathcal C_\mathbf F,\sigma)\in(\mathcal C_\mathbf I,\mathcal C_\mathbf F,U)$ be a convertible code. Then, $\Delta_{\mathrm{GHW}}\ge\Delta_{\mathrm{avg}}$.
\end{theorem}

The four optimization problems in Propositions \ref{prop:rank}, \ref{prop2}, \ref{prop:erasure}, \ref{cor:ghw} and three Theorems \ref{thm:main}, \ref{thm1}, \ref{thm:ghw} establish how tight the four lower bounds $\Delta_{\mathrm{part}},\Delta_{\rank},\Delta_{\mathrm{GHW}},\Delta_{\mathrm{avg}}$ are.
\begin{corollary}\label{cor:2}
Let $(\mathcal C_\mathbf I,\mathcal C_\mathbf F,\sigma)\in(\mathcal C_\mathbf I,\mathcal C_\mathbf F,U)$ be a convertible code. Then, $\Delta_{\mathrm{part}}\ge \Delta_{\rank}\ge \Delta_{\mathrm{GHW}}\ge \Delta_{\mathrm{avg}}$.
\end{corollary}

\section{Bound Comparisons}\label{sec:cross-family}

In this section, we show our new bounds can cover or strictly tighter than the known bounds. And we propose an optimal conversion for practice codes in Section \ref{sub:VD}. 

\subsection{Scalar codes}\label{sub:VA}

\begin{lemma}[{\cite[Prop.~9]{gruica2026linear}}]\label{lem:4}
	Let $(\mathcal C_\mathbf I,\mathcal C_\mathbf F,\sigma)$ be a convertible code with $\lambda_I>1,\lambda_F=1,\alpha=1$ and $k_{I_i}\geq 1$ for all $i\in[\lambda_I]$. Then, the read bandwidth $\gamma_R$ is lower bounded by the minimum value $\Delta_{\mathrm{linear}}=\sum_{v\in V}\beta_v$ satisfying
	\begin{equation*}
		\sum_{v\in V_i}\beta_v \ge\max_{1\le t\le k_{I_i}} \left\{k_{I_i}-t+1-(|U_i|-d_t(\mathcal C_\mathbf F)+1)^+\right\}
	\end{equation*}
	for each $i\in[\lambda_I]$, where $(*)^+=\max\{*,0\}$, and $d_t(\mathcal C)$ denotes the $t$-th generalized Hamming weight as defined in \cite{wei1991generalized}. 
\end{lemma}

Recall that the BGHWs are exactly the generalized Hamming weight when $\alpha=1$. Lemma \ref{lem:4} comes from a special restriction in Proposition \ref{cor:ghw}.

\begin{corollary}\label{cor:3}
	Let $(\mathcal C_\mathbf I,\mathcal C_\mathbf F,\sigma)\in(\mathcal C_\mathbf I,\mathcal C_\mathbf F,U)$ be a convertible code with $\lambda_I>1,\lambda_F=1$ and $\alpha=1$. Then, $\Delta_{\mathrm{part}}= \Delta_{\rank}\ge \Delta_{\mathrm{GHW}}\ge \Delta_{\mathrm{avg}}\ge \Delta_{\mathrm{linear}}$.
\end{corollary}
\begin{proof}
	By Corollaries \ref{cor:scalar} and \ref{cor:2}, it is sufficient to prove $\Delta_{\mathrm{avg}}\ge \Delta_{\mathrm{linear}}$. Consider one special case $J=\{i\}$ and $|E_i|=\min\{|U_i|,d_t(\mathcal C_\mathbf F)-1\}$ for restrictions in Proposition \ref{cor:ghw}. Then,
	\begin{equation}\label{eqn16}
		\frac{|E_i|}{|U_i|}\sum_{v\in U_i}\beta_v+\sum_{v\in P_i}\beta_v \ge k_{I_i} -k_{\mathcal C_F^{\{i\}}} (|E_i|) -|U_J\setminus E_J|.
	\end{equation}
	Since $0\le|E_i|\le|U_i|$ and $\beta_v\ge0$, we have
	\begin{equation}\label{eqn17}
		\sum_{v\in V_i}\beta_v = \sum_{v\in U_i}\beta_v+\sum_{v\in P_i}\beta_v \ge \frac{|E_i|}{|U_i|}\sum_{v\in U_i}\beta_v+\sum_{v\in P_i}\beta_v. 
	\end{equation}
	We claim that $k_{\mathcal C_F^{\{i\}}}(|E_i|)\le t-1$. According to Lemma \ref{lem:kc} and $|E_i|\le d_t(\mathcal C_\mathbf F)-1<d_t(\mathcal C_F)$, we have
	\begin{equation*}
		k_{\mathcal C_\mathbf F}(|E_i|) = \max\{\ell:d_\ell^{\mathrm{blk}}(\mathcal C_{\mathbf F})\le |E_i|\} \le t-1.
	\end{equation*}
	Since $\mathcal C_\mathbf F^{\{i\}}\subseteq\mathcal C_\mathbf F$, we derive  $k_{\mathcal C_\mathbf F^{\{i\}}}(|E_i|)\le k_{\mathcal C_\mathbf F}(|E_i|)\le t-1$. Together with \eqref{eqn16} and \eqref{eqn17}, we have conclusion $\Delta_{\mathrm{avg}}\ge \Delta_{\mathrm{linear}}$.
\end{proof}

\subsection{MDS codes}\label{sub:VB}

\begin{lemma}[{\cite[Thm.~4]{maturana2023bandwidth}}]\label{lem:5}
	Let $(\mathcal C_\mathbf I,\mathcal C_\mathbf F,\sigma)$ be a convertible code with $\lambda_I>1$ MDS $(n_I,k_I,\alpha)_q$ initial codes and $\lambda_F=1$ MDS $(n_F,k_F,\alpha)_q$ final code, where $\alpha\ge1$. Then, the read bandwidth $\gamma_R$ is lower bounded by 
	\begin{equation*}
		\Delta_{\mathrm{MDS}}=\begin{cases}
			\alpha\lambda_I k_I,& \mbox{if } r_F\ge k_I,\\
			\alpha\lambda_I r_F,& \mbox{if } r_F<k_I, r_F\le r_I,\\
			\alpha\lambda_I \left[ r_I+ k_I\left( 1-\frac{r_I}{r_F} \right) \right],& \mbox{if } r_I<r_F<k_I,
		\end{cases}
	\end{equation*}
	where $r_I=n_I-k_I\ge0$ and $r_F=n_F-k_F\ge0$. 
\end{lemma}

Lemma \ref{lem:5} comes from a special restriction in Proposition \ref{cor:ghw} with the fact that the number of unchanged nodes satisfies $|U_i|\le k_{I_i},i\in[\lambda_I]$ for MDS convertible codes~\cite[Lem.11]{maturana2022convertible}

\begin{corollary}\label{cor:4}
	Let $(\mathcal C_\mathbf I,\mathcal C_\mathbf F,\sigma)$ be a convertible code with $\lambda_I>1$ MDS $(n_I,k_I,\alpha)_q$ initial codes and $\lambda_F=1$ MDS $(n_F,k_F,\alpha)_q$ final code, where $\alpha\ge1$.  Then, $\Delta_{\mathrm{part}}\ge \Delta_{\rank}\ge \Delta_{\mathrm{GHW}}\ge \Delta_{\mathrm{avg}}\ge \Delta_{\mathrm{MDS}}$.
\end{corollary}

\begin{proof}
	By Corollary \ref{cor:2}, it is sufficient to prove $\Delta_{\mathrm{avg}}\ge \Delta_{\mathrm{MDS}}$. We claim that $k_{\mathcal C_\mathbf F}(\ell)=\alpha(\ell-r_F)^+$. For any $S\subseteq U\sqcup W$, since $\mathcal C_\mathbf F$ is an MDS code, we have $\rank(\mathbf G_\mathbf F|_S) = \alpha\min\{|S|,k_F\}$. By the rank-nullity theorem,
	\begin{equation}\label{eqn20}
	\begin{split}
		\dim\mathcal C_\mathbf F(S) &= \alpha k_F-\rank(\mathbf G_\mathbf F|_S)\\
		&= \alpha k_F-\alpha\min\{|S|,k_F\}\\
		&= \alpha(k_F-|S|)^+.
	\end{split}
	\end{equation}
	Denote $L=\{S:S\subseteq U\sqcup W, |(U\sqcup W)\setminus S|\le \ell\}$. According to $k_F=n_F-r_F=|U\sqcup W|-r_F$ and \eqref{def:kcl}, we have
	\begin{equation}\label{eqn21}
	\begin{split}
		k_{\mathcal C_\mathbf F}(\ell) 
		&= \max_{S\in L} \dim\mathcal C_\mathbf F(S)\\
		&= \max_{S\in L} \alpha(k_F-|S|)^+\\
		&= \max_{S\in L} \alpha(|U\sqcup W|-r_F-|S|)^+\\
		&= \max_{S\in L} \alpha(|(U\sqcup W)\setminus S|-r_F)^+\\
		&= \alpha(\ell-r_F)^+.
	\end{split}
	\end{equation}
	Since $\mathcal C_\mathbf F^{\{i\}}\subseteq\mathcal C_\mathbf F$,
	\begin{equation}\label{eqn18}
		k_{\mathcal C_\mathbf F^{\{i\}}}(\ell) \le k_{\mathcal C_\mathbf F}(\ell) = \alpha(\ell-r_F)^+.
	\end{equation}
	In the restriction of Proposition \ref{cor:ghw}, set $J=\{i\}$ and $|E_i|=\min\{|U_i|,r_F\}$, as in the proof of Corollary \ref{cor:3} together with \eqref{eqn18}, we obtain 
	\begin{equation}\label{eqn19}
		\sum_{v\in V_i}\beta_v \ge \frac{|E_i|}{|U_i|}\sum_{v\in U_i}\beta_v+\sum_{v\in P_i}\beta_v \ge \alpha(k_I-|U_i|+|E_i|).
	\end{equation}
	Further, we have following three cases:
	\begin{itemize}
		\item Case 1: $r_F\ge|U_i|$. Then, $|E_i|=|U_i|$ and $\sum_{v\in V_i}\beta_v\ge\alpha k_I$.
		\item Case 2: $0\le r_F<|U_i|$ and $r_F\le r_I$. Then, $|E_i|=r_F$ and $\sum_{v\in V_i}\beta_v\ge\alpha(k_I-|U_i|+r_F)$.
		\item Case 3: $r_I<r_F<|U_i|$. Also, $|E_i|=r_F$. By \eqref{eqn19} and
			\begin{equation*}
				\sum_{v\in V_i}\beta_v = \sum_{v\in U_i}\beta_v+\frac{|U_i|}{r_F}\sum_{v\in P_i}\beta_v-\left(\frac{|U_i|}{r_F}-1\right)\sum_{v\in P_i}\beta_v,
			\end{equation*}
			we have
			\begin{equation*}
				\sum_{v\in V_i}\beta_v \ge \frac{\alpha|U_i|}{r_F}(k_I-|U_i|+r_F) - \left( \frac{|U_i|}{r_F}-1 \right)\sum_{v\in P_i}\beta_v.
			\end{equation*}
			Since $\beta_v\in[0,\alpha]$ and $V_i=U_i\sqcup P_i$,
			\begin{equation*}
				\sum_{v\in P_i}\beta_v \le \alpha|P_i| = \alpha(k_I+r_I-|U_i|).
			\end{equation*}
			Hence,
			\begin{equation*}
				\sum_{v\in V_i}\beta_v \ge \alpha\left( r_I+k_I-\frac{|U_i|r_I}{r_F} \right).
			\end{equation*}
	\end{itemize}
	Combining the above three cases with the fact that $|U_i|\le k_I$~\cite[Lem.11]{maturana2022convertible}, we obtain 
	\begin{equation*}
		\sum_{i\in[\lambda_I]}\sum_{v\in V_i}\beta_v\ge\Delta_{\mathrm{MDS}}.
	\end{equation*}
	Therefore, as a special restriction in Proposition \ref{cor:ghw}, we have $\Delta_{\mathrm{avg}}\ge\Delta_{\mathrm{MDS}}$. 
\end{proof}

	In fact, the strict inequality in Corollary \ref{cor:4} can hold. In what follows, we show the explicit $\Delta_{\mathrm{GHW}}$ which implies $\Delta_{\mathrm{GHW}}>\Delta_{\mathrm{MDS}}$ if $r_F\nmid\alpha(r_F-r_I), r_I<r_F<k_I$ and $|U|=\lambda_I k_I$.
\begin{corollary}\label{cor5}
	Let $(\mathcal C_\mathbf I,\mathcal C_\mathbf F,\sigma)$ be a convertible code with $\lambda_I>1$ MDS $(n_I,k_I,\alpha)_q$ initial codes and $\lambda_F=1$ MDS $(n_F,k_F,\alpha)_q$ final code, where $\alpha\ge1$.  If $|U|=\lambda_I k_I$ and $r_I<r_F<k_I$, then
	\begin{equation}\label{eqn22}
		\Delta_{\mathrm{GHW}} = \lambda_I\left[ \alpha r_F+(k_I-r_F)\left\lceil \frac{\alpha(r_F-r_I)}{r_F} \right\rceil \right].
	\end{equation}
\end{corollary}

\begin{proof}
	Since $|U|=\lambda_I k_I$, $|U_i|=k_I$ for $i\in[\lambda_I]$. Let $T=(U\sqcup W)\setminus E_J$ for any $E_J\subseteq U_J$ and $J\subseteq[\lambda_I]$. 
	
	 We claim that $\mathcal C_\mathbf F(T)\subseteq\mathcal C_\mathbf F^J$. Suppose
	\begin{equation*}
		\mathbf c=(\mathbf m_1,\mathbf m_2,\dots,\mathbf m_{\lambda_I})\mathbf G_\mathbf F\in\mathcal C_\mathbf F(T)
	\end{equation*}
	 then $\mathbf c_T=\mathbf0$. Since $U_{J^c}\subseteq T$, we have $\mathbf c_{U_i}=\mathbf0$ for each $i\in J^c$. This means $\mathbf m_i\mathbf G_{I_i}|_{U_i}=\mathbf c_{U_i}=\mathbf0$. Since $|U_i|=k_I$ and initial codes are MDS codes, $\rank(\mathbf G_{I_i}|_{U_i})=\alpha k_I$. Hence, $\mathbf m_i=\mathbf0$ for $i\in J^c$. According to \eqref{def:CFJ}, we have $\mathbf c\in\mathcal C_\mathbf F^J$. Then, $\mathcal C_\mathbf F(T)\subseteq\mathcal C_\mathbf F^J$. 
	 
	  Further, $\mathcal C_\mathbf F(T)\subseteq\mathcal C_\mathbf F^J\subseteq\mathcal C_\mathbf F$ implies
	 \begin{equation*}
	 \begin{split}
	 	\alpha(|E_J|-r_F)^+ 
		&\overset{(a)}{=} \dim\mathcal C_\mathbf F(T) 
	 	\le k_{\mathcal C_\mathbf F^J}(|E_{J}|) \\
	 	&\le k_{\mathcal C_\mathbf F}(|E_J|) \overset{(b)}{=} \alpha(|E_J|-r_F)^+,
	 \end{split}
	 \end{equation*}
	 where $(a)$ holds by \eqref{eqn20}, and $(b)$ comes from \eqref{eqn21}. Thus, the restriction in Proposition \ref{prop:erasure} gives
	 \begin{equation}\label{eqn27}
	 	\sum_{i\in E_J\sqcup P_J}\beta_i\ge \alpha\min\{|E_J|,r_F\}.
	 \end{equation}
	 Since $r_F<k_I$ and $|U_i|=k_I$, choose $E_i\subseteq U_i$ with $|E_i|=r_F$ such that $\beta_v\le \beta_u$ for all $v\in E_i, u\in U_i\setminus E_i$. Note that $|P_i|=r_I$ since $V_i=U_i\sqcup P_i$. By $\beta_v\in[0,\alpha]$, we have
	 \begin{equation*}
	 	\sum_{v\in E_i}\beta_v \ge \alpha r_F-\sum_{v\in P_i}\beta_v \ge \alpha(r_F-r_I),
	 \end{equation*}
	 which implies there exists some $v\in E_i$ such that
	 \begin{equation*}
	 	\beta_u \ge \beta_v \ge \left\lceil \frac{\alpha(r_F-r_I)}{r_F} \right\rceil,\ \text{for all } u\in U_i\setminus E_i.
	 \end{equation*}
	 Hence,
	 \begin{equation*}
	 \begin{split}
	 	\sum_{v\in V_i}\beta_v &= \sum_{v\in P_i\sqcup E_i} \beta_v + \sum_{v\in U_i\setminus E_i}\beta_v\\
	 	&\ge \alpha r_F + (k_I-r_F)\left\lceil \frac{\alpha(r_F-r_I)}{r_F} \right\rceil.
	 \end{split}
	 \end{equation*}
	 Since the initial codes are same, we have
	 \begin{equation*}
	 	\Delta_{\mathrm{GHW}} \ge \lambda_I\left[ \alpha r_F+(k_I-r_F)\left\lceil \frac{\alpha(r_F-r_I)}{r_F} \right\rceil \right].
	 \end{equation*}

	 To attain equality above, set $\beta_v=\alpha$ for all $v\in P_i$, and assign the $r_F$ smallest values of $\beta_v$ in $U_i$ to be either
	 \begin{equation*}
	 	\left\lceil \frac{\alpha(r_F-r_I)}{r_F} \right\rceil \text{ or } \left\lfloor \frac{\alpha(r_F-r_I)}{r_F} \right\rfloor
	 \end{equation*}
	 with their sum equal to $\alpha(r_F-r_I)$. For the remaining $k_I-r_F$ nodes in $U_i$, set
	 \begin{equation*}
	 	\beta_v = \left\lceil \frac{\alpha(r_F-r_I)}{r_F} \right\rceil.
	 \end{equation*}
	 By the above assignment, any $r_F$ nodes in $U_i$ have a total read vector length of at least $\alpha(r_F-r_I)$. Since $0\leq\beta_v\leq\alpha$, we have
\begin{equation*}
    \sum_{v\in E_i\sqcup P_i}\beta_v
    \geq\alpha\min\{|E_i|,r_F\}
\end{equation*}
	for any $E_i\subseteq U_i$ by extending or restricting $E_i$ to a subset of size $r_F$.
	 Then, this assignment satisfies \eqref{eqn27} for any $J\subseteq[\lambda_I],E_J\subseteq U_J$ and achieves the right-side hand of \eqref{eqn22}. Hence, the equality is attained.
\end{proof}

Comparing $\Delta_{\mathrm{MDS}}$ and $\Delta_{\mathrm{GHW}}$ in Corollary \ref{cor5}, we have the following gap
\begin{equation}\label{eqn24}
	\frac{\Delta_{\mathrm{GHW}}-\Delta_{\mathrm{MDS}}}{\lambda_I(k_I-r_F)}=\left(\left\lceil\frac{\alpha(r_F-r_I)}{r_F}\right\rceil-\frac{\alpha(r_F-r_I)}{r_F}\right),
\end{equation}
which is positive exactly when $r_F\nmid\alpha(r_F-r_I)$. We give a toy example to show the gap.
\begin{example}\label{ex:strict}
	Let $(\mathcal C_\mathbf I,\mathcal C_\mathbf F,\sigma)$ be a convertible code with $2$ systematic MDS $(7,6,2)_q$ initial codes and $1$ systematic MDS $(15,12,2)_q$ final code. Suppose that all six systematic nodes of each initial code are unchanged. Then $|U_1|=|U_2|=6$, $|P_1|=|P_2|=1$, and $|W|=3$. Note that $r_I=1< r_F=3< k_I=6$. Hence,
	\begin{equation*}
	\begin{split}
		\Delta_{\mathrm{MDS}} &= 2\times 2 \times \left[ 1 + 6 \left( 1- \frac{1}{3} \right) \right] = 20\\
		\Delta_{\mathrm{GHW}} &= 2 \times \left[ 2\times 3+(6-3)\left\lceil \frac{2\times(3-1)}{3} \right\rceil \right] = 24.
	\end{split}
	\end{equation*}
	Therefore, the bound in Corollary \ref{cor5} is strictly tighter than that in Lemma \ref{lem:5}. 
\end{example}

The gap showed in \eqref{eqn24} gives the following necessary condition for attainable $\Delta_{\mathrm{MDS}}$.
\begin{corollary}\label{cor:packet-divisibility}
	Let $(\mathcal C_\mathbf I,\mathcal C_\mathbf F,\sigma)$ be a convertible code with $\lambda_I>1$ MDS $(n_I,k_I,\alpha)_q$ initial codes and $\lambda_F=1$ MDS $(n_F,k_F,\alpha)_q$ final code, where $\alpha\ge1$.  Suppose $|U|=\lambda_I k_I$ and $r_I<r_F<k_I$. If $\gamma_R=\Delta_{\mathrm{MDS}}$, then
	\begin{equation*}
		\frac{r_F}{\gcd(r_F,r_I)} \Bigm| \alpha.
	\end{equation*}
\end{corollary}
\begin{proof}
	By \eqref{eqn24}, we have $r_F\mid\alpha(r_F-r_I)$. This means $r_F\mid\alpha r_I$, which completes the proof.
\end{proof}

In \cite[Sec.~V.B]{ramkumar2026merge}, the convertible codes attain $\Delta_{\mathrm{MDS}}$ at $\alpha=r_F/\gcd(r_F,r_I)$ under the assumptions that $\beta_v=c,v\in U$ for a constant number $c\in[0,\alpha]$, and $\beta_v=\alpha,v\in P$. Corollary~\ref{cor:packet-divisibility} removes these two assumptions imposed in \cite{ramkumar2026merge} for proving the minimality of the sub-packetization.

\subsection{Locally recoverable codes (LRCs)}\label{sub:VC}

In this subsection, we show that $\Delta_{\rank}$ can recover the bound \cite[Thm.~1]{chopra2026globalbandwidth} in Corollary \ref{cor:7}.
\begin{definition}[$(r,\delta)$-locality~\cite{gopalan2012locality,prakash2012Optimal}]
	Let $\mathcal C$ be an $(n,k,\alpha)_q$ code, and let $1\le r\le k$ and $\delta\ge2$. Then, a code symbol $\mathbf c_i$ in $(\mathbf c_1,\mathbf c_2,\dots,\mathbf c_n)\in\mathcal C$ has $(r,\delta)$-locality if there exists a repair set $S\subseteq[n]$ such that
	\begin{enumerate}
		\item $i\in S$ with $|S|\le r+\delta-1$,
		\item and the minimum distance of the punctured code $\mathcal C_S$ satisfies $d(\mathcal C_S)\ge\delta$,
	\end{enumerate}
	where the punctured code $\mathcal C_S$ denotes the projection of $\mathcal C$ onto the coordinates in $S$.
\end{definition}

\begin{corollary}\label{cor:7}
	Let $(\mathcal C_\mathbf I,\mathcal C_\mathbf F,\sigma)$ be a convertible code with $\lambda_I>1$ systematic initial codes and $\lambda_F=1$ systematic final code, where $\alpha\ge1$. Suppose $\mu,\ell\ge 1$,
	\begin{itemize}
		\item each initial code consists of $\mu$ disjoint local groups and $g_I$ initial global parity nodes, where each local group contains $r$ information nodes and serves as a repair set for each of its information nodes with $(r,\ell+1)$-locality, and $\ell$ local parity nodes,
		\item the unchanged nodes are the $\lambda_I\mu$ local groups, all initial global parity nodes are retired, and $g_F$ final global parity nodes are written,
		\item the initial and final codes have minimum Hamming distances $d_I=g_I+\ell+1$ and $d_F=g_F+\ell+1$, respectively.
	\end{itemize}
	Let $g=\min\{g_F,r\}$ and $h=\min\{g_I,g\}$. Then,
	\begin{equation*}
		\Delta_{\rank}\ge\lambda_I\alpha\left[h+\frac{\mu(r+\ell)}{g+\ell}(g-h)\right].
	\end{equation*}
\end{corollary}

\begin{proof}
	For some $i\in[\lambda_I]$, let $L_{i,j}\subseteq U_i$ be $j$-th local group. Then, $|L_{i,j}|=r+\ell\ge g+\ell$. Choose $E\subseteq L_{i,j}$ with $|E|=g+\ell<d_F$. Set $S=V\setminus(P_i\sqcup E)$. Then, $\mathbf x_S$ and $\mathbf y_W$ determine all final nodes outside $E$. Together with $|E|<d_F$, we have
	\begin{equation*}
		H_q(\mathbf y_W,\mathbf x_S) = \alpha k_F.
	\end{equation*}
	Since the nodes in $S\setminus L_{i,j}$ are determined by the information nodes outside $L_{i,j}$ and $S=(V\setminus(P_i\sqcup L_{i,j}))\sqcup (L_{i,j}\setminus E)$, we have
	\begin{equation*}
		H_q(\mathbf x_S)\le \alpha(k_F-r) +\alpha(r-g)= \alpha(k_F-g).
	\end{equation*}
	Hence, by $\rho_S=H_q(\mathbf y_W,\mathbf x_S) - H_q(\mathbf x_S)$ in \eqref{eqn9} and Proposition \ref{prop:rank},
	\begin{equation*}
		\sum_{v\in V\setminus S}\beta_v = \sum_{v\in P_i\sqcup E}\beta_v \ge \rho_S \ge \alpha g.
	\end{equation*}
	Summing over all $E\subseteq L_{i,j}$ with $|E|=g+\ell$ gives
	\begin{equation}\label{eqn30}
		\sum_{\substack{E\subseteq L_{i,j}\\ |E|=g+\ell}} \sum_{v\in P_i\sqcup E}\beta_v \ge \binom{r+\ell}{g+\ell}\alpha g.
	\end{equation}
	Note that
	\begin{equation}\label{eqn31}
		\sum_{\substack{E\subseteq L_{i,j}\\ |E|=g+\ell}} \sum_{v\in E}\beta_v = \binom{r+\ell-1}{g+\ell-1}\sum_{v\in L_{i,j}}\beta_v.
	\end{equation}
	Combining \eqref{eqn30} and \eqref{eqn31}, we have
	\begin{equation*}
		\sum_{v\in P_i}\beta_v + \frac{g+\ell}{r+\ell}\sum_{v\in L_{i,j}}\beta_v \ge \alpha g.
	\end{equation*}
	Summing over all $j\in[\mu]$ and dividing by $\mu$, since $U_i=\sqcup_{j\in[\mu]}L_{i,j}$, we have
	\begin{equation}\label{eqn26}
		\sum_{v\in P_i}\beta_v + \frac{g+\ell}{\mu(r+\ell)} \sum_{v\in U_i}\beta_v\ge \alpha g.
	\end{equation}
	Since $|P_i|=g_I$ and $\beta_v\in[0,\alpha]$, we have $\sum_{v\in P_i}\beta_v \le \alpha g_I$. Together with \eqref{eqn26} and $h=\min\{g_I,g\}$, we have
	\begin{equation*}
		\sum_{v\in U_i}\beta_v \ge \frac{\mu(r+\ell)}{g+\ell}\alpha(g-h).
	\end{equation*}
	Again by \eqref{eqn26} and $V_i=U_i\sqcup P_i$, we derive that $\sum_{v\in V_i}\beta_v$ equals 
	\begin{equation*}
	\begin{split} 
		& \sum_{v\in P_i}\beta_v + \frac{g+\ell}{\mu(r+\ell)}\sum_{v\in U_i}\beta_v + \left(1-\frac{g+\ell}{\mu(r+\ell)} \right)\sum_{v\in U_i}\beta_v \\
		&\ge \alpha g+ \left(1-\frac{g+\ell}{\mu(r+\ell)} \right)\frac{\mu(r+\ell)}{g+\ell}\alpha(g-h)\\
		&=\alpha\left[ h+\frac{\mu(r+\ell)}{g+\ell}(g-h) \right].
	\end{split}
	\end{equation*}
	Summing over $i\in[\lambda_I]$ completes the proof. 
\end{proof}

	Unlike the specific LRC information-theoretic approach of Chopra et al. \cite{chopra2026globalbandwidth}, Proposition \ref{prop:rank} applies to arbitrary linear code conversions and allows us to derive lower bounds on read bandwidth for different code families by choosing appropriate subsets $S\subseteq V$ according to their code structures.

\subsection{Optimal conversion from EVENODD to RDP}\label{sub:VD}

We propose an optimal conversion from EVENODD codes to a RDP code. Let $p$ be an odd prime and $\alpha=p-1$. 
\begin{definition}[{\cite[Sec.~\uppercase\expandafter{\romannumeral3}.A]{blaum1995evenodd}}]\label{def:eve}
	A $(p+2,p,\alpha)_2$ EVENODD code consists of codewords $\mathbf c=(\mathbf a_0,\dots,\mathbf a_{p-1},\mathbf R,\mathbf D)$, where $\mathbf a_j=(a_{0,j},\dots,a_{p-2,j})\in\mathbb F_2^\alpha, \mathbf R=(R_0,\dots,R_{p-2}), \mathbf D=(D_0,\dots,D_{p-2})$ and
	\begin{equation*}
		R_i=\sum_{j=0}^{p-1}a_{i,j},\ 
		D_i=\sum_{j=0}^{p-1}a_{i-j,j}+\sum_{j=0}^{p-1}a_{p-1-j,j},
	\end{equation*}
	where $0\le i\le p-2$, all row indices are taken modulo $p$, and $a_{p-1,j}=0$ for $0\le j\le p-1$.
\end{definition}

\begin{definition}[{\cite[Sec.~5]{Corbett2004RDP}}]\label{def:rdp}
	A $(p+1,p-1,\alpha)_2$ RDP code consists of codewords $\mathbf c=(\mathbf a_0,\dots,\mathbf a_{p-2},\mathbf P,\mathbf Q)$, where $\mathbf a_j=(a_{0,j},\dots,a_{p-2,j})\in\mathbb F_2^\alpha, \mathbf P=(P_0,\dots,P_{p-2}), \mathbf Q=(Q_0,\dots,Q_{p-2})$ and 
	\begin{equation*}
		P_i=\sum_{j=0}^{p-2}a_{i,j},\ 
		Q_i=\sum_{j=0}^{p-2}a_{i-j,j}+P_{i+1},
	\end{equation*}
	where $0\le i\le p-2$, all row indices are taken modulo $p$, and $P_{p-1}=a_{p-1,j}=0$ for $0\le j\le p-2$.
\end{definition}

\begin{figure}[t]
	\centering
	\input{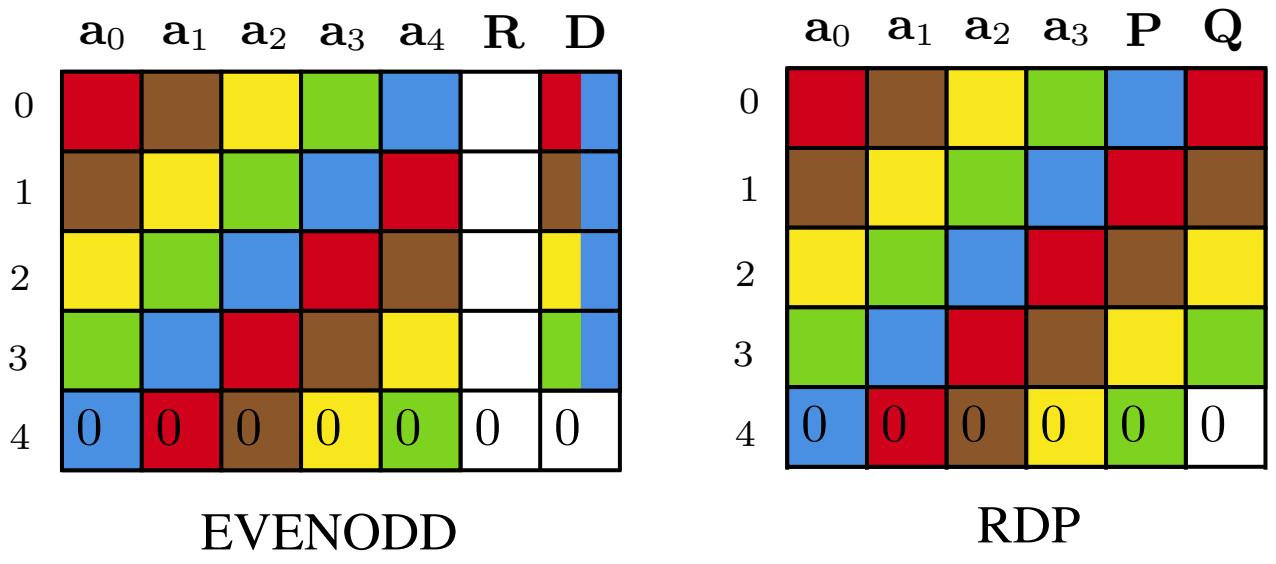}
	\caption{Two examples for $(7,5,4)_2$ EVENODD code and for $(6,4,4)_2$ RDP code, where $p=5$. Colors correspond to the calculation rules of $\mathbf D$ in Definition \ref{def:eve} and of $\mathbf Q$ in Definition \ref{def:rdp}. The last row dose not exist in practical.}
	\label{fig:evenodd}
\end{figure}

Here, we provide Figure~\ref{fig:evenodd} to show the calculation rules for the diagonal parities $\mathbf D$ for EVENODD codes and $\mathbf Q$ for RDP codes.

\begin{lemma}[{\cite[Thm.~1]{Corbett2004RDP}\cite[Thm.~4.1]{blaum1995evenodd}}]\label{lem:everdp}
	EVENODD and RDP are MDS array codes with two parity-check columns.
\end{lemma}

\begin{construction}\label{con1}
	Let $s=6t+1$ be prime, where $t\ge1$. Set $\lambda_I=2t,\lambda_F=1$ and $\alpha=s-1$.
	\begin{itemize}
		\item Initial codes: For each $\theta\in[\lambda_I]$, let $\mathcal C_{I_\theta}$ be a $(5,3,\alpha)_2$ MDS array code obtained by stacking $\alpha/2$ independent $(5,3,2)_2$ EVENODD codes with codewords
			\begin{equation*}
				\mathbf x=(\mathbf a_{\theta,0},\mathbf a_{\theta,1},\mathbf a_{\theta,2},\mathbf R_\theta,\mathbf D_\theta)=\begin{pmatrix}
					\mathbf x_\theta^{(0)}\\
					\mathbf x_\theta^{(1)}\\
					\vdots\\
					\mathbf x_\theta^{(\alpha/2-1)}
				\end{pmatrix}\in\mathcal C_{I_\theta},
			\end{equation*}
			where $\mathbf x_\theta^{(h)}$ is a codeword of a $(5,3,2)_2$ EVENODD code, and $\mathbf a_{\theta,j}=(a_{\theta,0,j},\dots,a_{\theta,\alpha-1,j})^\top$ for $j\in\{0,1,2\}$.
		\item \textit{Read vectors:} For each $\theta\in[\lambda_I]$, let $i\in\{0,6,\dots,\alpha-6\}$. Set $\mathbf d_{\mathbf a_{\theta,0}} = (a_{\theta,i,0})_i, \mathbf d_{\mathbf a_{\theta,2}} = (a_{\theta,i+5,2})_i, \mathbf d_{\mathbf R_\theta} = \mathbf R_\theta$,
			\begin{equation*}
			\begin{split}
				\mathbf d_{\mathbf a_{\theta,1}} &= \left( \sum_{\ell=0}^{5}a_{\theta,i+\ell,1} \right)_i, \\
				\mathbf d_{\mathbf D_\theta} &= (D_{\theta,i}, D_{\theta,i+1}+D_{\theta,i+2},\\
				&\qquad D_{\theta,i+2}+D_{\theta,i+3}+D_{\theta,i+4},D_{\theta,i+4}+D_{\theta,i+5})_i.
			\end{split}
			\end{equation*}
		\item Final codes: Let $\mathcal C_F$ be the $(s+1,s-1,\alpha)_2$ RDP code with codewords
			\begin{equation*}
				\mathbf y=(\mathbf a_{1,0},\mathbf a_{1,1},\mathbf a_{1,2},\dots,\mathbf a_{\lambda_I,0},\mathbf a_{\lambda_I,1},\mathbf a_{\lambda_I,2},\mathbf P,\mathbf Q).
			\end{equation*}
	\end{itemize}
\end{construction}

\begin{theorem}
	The convertible code in Construction \ref{con1} satisfies $\Delta_{\mathrm{part}}\ge\Delta_{\rank}\ge 13\lambda_I\alpha/6 >\Delta_{\mathrm{GHW}}=\Delta_{\mathrm{avg}}=\Delta_{\mathrm{MDS}}=2\lambda_I\alpha$. Moreover, it has optimal read bandwidth $\gamma_R=13\lambda_I\alpha/6$.
\end{theorem}

\begin{proof}
	In Construction \ref{con1}, we have $|U_\theta|=3, |P_\theta|=2$ for $\theta\in[\lambda_I]$, and $|U|=\lambda_Ik_I=3\lambda_I=s-1, |W|=2$. Since $r_I=r_F=2<k_I=3$, by Lemma \ref{lem:5}, we have $\Delta_{\mathrm{MDS}}=2\lambda_I\alpha$. The \eqref{eqn27} in the proof of Corollary \ref{cor5} only relies on $|U|=\lambda_Ik_I$. Then, the restriction in Proposition \ref{prop:erasure} reduces to
	\begin{equation*}
		\sum_{v\in E_J\sqcup P_J}\beta_v \ge \alpha\min\{|E_J|,2\}
	\end{equation*}
	Setting $\beta_v=\alpha$ for $v\in P$ and $\beta_v=0$ for $v\in U$, for any $J\subseteq[\lambda_I]$ and $E_J\subseteq U_J$, by $|P_\theta|=2$, we have 
	\begin{equation*}
		\sum_{v\in E_J\sqcup P_J}\beta_v = \alpha|P_J|=2\alpha|J|\ge \alpha\min\{|E_J|,2\}.
	\end{equation*}
	Then, Proposition \ref{prop:erasure} implies $\sum_{v\in V}\beta_v = \alpha|P|=2\lambda_I\alpha\ge\Delta_{\mathrm{GHW}}$. By Corollary \ref{cor:4} and $\Delta_{\mathrm{MDS}}=2\lambda_I\alpha$, $\Delta_{\mathrm{GHW}}=\Delta_{\mathrm{avg}}=\Delta_{\mathrm{MDS}}=2\lambda_I\alpha$.	
	For $\Delta_{\rank}$, we consider following two choices of $S$ in Proposition \ref{prop:rank}. On the one hand, let $S=V\setminus U_\theta$. Thus, $H_2(\mathbf y_W\mid\mathbf x_S,\mathbf x_{U_\theta})=H_2(\mathbf y_W\mid\mathbf x_V)=0$. By 
	\begin{equation*}
	\begin{split}
		H_2(\mathbf y_W,\mathbf x_{U_\theta}\mid \mathbf x_S) &= H_2(\mathbf x_{U_\theta}\mid \mathbf x_S)+H_2(\mathbf y_W\mid\mathbf x_S,\mathbf x_{U_\theta}) \\
		&= H_2(\mathbf x_{U_\theta}\mid\mathbf x_S),\\
		H_2(\mathbf y_W,\mathbf x_{U_\theta}\mid \mathbf x_S) &= H_2(\mathbf y_W\mid\mathbf x_S)+H_2(\mathbf x_{U_\theta}\mid\mathbf x_S,\mathbf y_W),
	\end{split}
	\end{equation*}
	we have
	\begin{equation}\label{eqn28}
	\begin{split}
		\rho_S &= H_2(\mathbf y_W\mid \mathbf x_S)\\
		&= H_2(\mathbf x_{U_\theta}\mid \mathbf x_S)-H_2(\mathbf x_{U_\theta}\mid\mathbf x_S,\mathbf y_W)\\
		&=\alpha-H_2(\mathbf x_{U_\theta}\mid\mathbf x_S,\mathbf y_W),
	\end{split}
	\end{equation}
	where last equation comes from $H_2(\mathbf x_{U_\theta}\mid \mathbf x_S)=H_2(\mathbf x_{U_\theta}\mid \mathbf x_{P_\theta})=H_2(\mathbf x_{V_\theta})-H_2(\mathbf x_{P_\theta})=3\alpha-2\alpha=\alpha$ by Lemma \ref{lem:everdp}.
	
	In what follows, we will derive an upper bound on $H_2(\mathbf x_{U_\theta}\mid\mathbf x_S,\mathbf y_W)$ by determining which subsymbols in $\mathbf a_{\theta,0},\mathbf a_{\theta,1},\mathbf a_{\theta,2}$ that can be determined by $\mathbf x_S,\mathbf y_W$. Give $\mathbf x_S$ and $\mathbf y_W$ such that
	\begin{equation}\label{eqn:known}
		\{\mathbf a_{u,j}\}_{u\in[\lambda_I]\setminus\{\theta\}, j\in\{0,1,2\}},\mathbf P,\mathbf Q,\mathbf R_\theta,\mathbf D_\theta \text{ known}.
	\end{equation}
	 By the parity-check equations in Definition \ref{def:rdp}, for $0\le i\le s-2$,
	\begin{equation}\label{eqn:Qi}
		Q_i = P_{i+1}+\sum_{\theta=1}^{\lambda_I}\sum_{j=0}^{2}a_{\theta,i-3(\theta-1)-j,j}.
	\end{equation}
	Define $T_i=\sum_{j=0}^{2}a_{\theta,i-3(\theta-1)-j,j}$ for $i\in\mathbb Z/ s\mathbb Z$. Then, for $0\le i\le s-2$, we obtain
	\begin{equation*}
	\begin{split}
		T_i &= Q_i-P_{i+1}-\sum_{\substack{u\in[\lambda_I]\\ u\ne\theta}}\sum_{j=0}^{2}a_{u,i-3(u-1)-j,j}.
	\end{split}
	\end{equation*}
	By \eqref{eqn:known} and \eqref{eqn:Qi}, we have
	\begin{equation}\label{eqn:Ti1}
		H_2(T_i\mid \mathbf x_S,\mathbf y_W)=0,\ 0\le i\le s-2.
	\end{equation}
	Since
	\begin{equation*}
		\sum_{i=0}^{s-1}T_i = \sum_{j=0}^{2}\sum_{i=0}^{s-2}a_{\theta,i,j}=\sum_{i=0}^{s-2}R_{\theta,i},
	\end{equation*}
	we obtain
	\begin{equation*}
		T_{s-1} = \sum_{i=0}^{s-2}(R_{\theta,i}+T_i),
	\end{equation*}
	which combining with \eqref{eqn:known} and \eqref{eqn:Ti1} implies
	\begin{equation}\label{eqn:Ti2}
		H_2(T_{s-1}\mid \mathbf x_S,\mathbf y_W)=0.
	\end{equation}
	All subscripts of $T_i$ are taken modulo $s$. For $0\le h<\alpha/2-1$, since
	\begin{equation*}
	\begin{split}
		R_{\theta,2h+2} &= a_{\theta,2h+2,0}+a_{\theta,2h+2,1}+a_{\theta,2h+2,2},\\
		R_{\theta,2h+3} &= a_{\theta,2h+3,0}+a_{\theta,2h+3,1}+a_{\theta,2h+3,2},\\
		D_{\theta,2h+2} &= (a_{\theta,2h+2,0}+a_{\theta,2h+3,2})+(a_{\theta,2h+3,1}+a_{\theta,2h+2,2}),
	\end{split}
	\end{equation*}
	we have
	\begin{equation*}
	\begin{split}
		T_{3\theta+2h} &= a_{\theta,2h+3,0}+a_{\theta,2h+2,1}+a_{\theta,2h+1,2}\\
		&=R_{\theta,2h+2}+R_{\theta,2h+3}+D_{\theta,2h+2}+a_{\theta,2h+1,2}
	\end{split}
	\end{equation*}
	Together with \eqref{eqn:known}, \eqref{eqn:Ti1} and \eqref{eqn:Ti2}, we have
	\begin{equation}\label{eqn:a12}
		H_2(a_{\theta,2h+1,2}\mid \mathbf x_S,\mathbf y_W)=0,\ 0\le h<\alpha/2-1.
	\end{equation}
	 Since $a_{\theta,s-1,1}=0$ by Definition \ref{def:rdp} and $a_{\theta,1,2}$ is known by \eqref{eqn:a12} for $h=0$, we can calculate $a_{\theta,\alpha-1,2}$ from
	\begin{equation*}
	\begin{split}
		T_{3(\theta-1)} &= a_{\theta,0,0}+a_{\theta,s-1,1}+a_{\theta,s-2,2}\\
		&= R_{\theta,0}+R_{\theta,1}+D_{\theta,1}+a_{\theta,1,2}+a_{\theta,\alpha-1,2}.
	\end{split}
	\end{equation*}
	Therefore, 
	\begin{equation}\label{eqn:oddpart}
		H_2(a_{\theta,1,2},a_{\theta,3,2},\dots,a_{\theta,\alpha-1,2} \mid \mathbf x_S,\mathbf y_W)=0.
	\end{equation}
	Since $H_2(\mathbf a_{\theta,0},\mathbf a_{\theta,1}\mid\mathbf a_{\theta,2},\mathbf x_S)=0$ by $\mathcal C_{I_\theta}$ is an MDS code and Lemma \ref{lem:everdp}, together with \eqref{eqn:oddpart}, we have
	\begin{equation}\label{eqn29}
		H_2(\mathbf x_{U_\theta}\mid\mathbf x_S,\mathbf y_W) = H_2(\mathbf a_{\theta,2}\mid\mathbf x_S,\mathbf y_W)  \le \frac{\alpha}{2}.
	\end{equation}
	Thus, \eqref{eqn28} and \eqref{eqn29} give
	\begin{equation}\label{eqn32}
		\sum_{v\in V\setminus S}\beta_v=\sum_{v\in U_\theta}\beta_v\ge\rho_S\ge\frac{\alpha}{2}.
	\end{equation}
	
	 On the other hand, let $S'=(V\setminus V_\theta)\sqcup\{w\}$ for $w\in U_\theta$. Since $H_2(\mathbf x_{U_\theta\setminus\{w\}}\mid\mathbf x_{S'},\mathbf y_W)=H_2(\mathbf y_W\mid \mathbf x_{V\setminus P_\theta})=0$ by $\mathcal C_{F}$ is an MDS code and Lemma \ref{lem:everdp}, we have
	 \begin{equation*}
	 \begin{split}
	 	\rho_{S'} &= H_2(\mathbf y_W\mid\mathbf x_{S'})\\
	 	&= H_2(\mathbf y_W,\mathbf x_{U_\theta\setminus\{w\}}\mid\mathbf x_{S'})- H_2(\mathbf x_{U_\theta\setminus\{w\}}\mid\mathbf x_{S'},\mathbf y_W)\\
	 	&= H_2(\mathbf x_{U_\theta\setminus\{w\}}\mid\mathbf x_{S'}) + H_2(\mathbf y_W\mid \mathbf x_{U_\theta\setminus\{w\}},\mathbf x_{S'})\\
	 	&= H_2(\mathbf x_{U_\theta\setminus\{w\}}) + H_2(\mathbf y_W\mid \mathbf x_{V\setminus P_\theta})
	 	= 2\alpha.
	 \end{split}
	 \end{equation*}
	 Hence, $\sum_{v\in V\setminus S'}\beta_v=\sum_{v\in V_\theta\setminus\{w\}}\beta_v \ge\rho_{S'}=2\alpha$.
	Summing over $w\in U_\theta$ implies
	\begin{equation}\label{eqn33}
		3\sum_{v\in V_\theta}\beta_v - \sum_{v\in U_\theta}\beta_v\ge 6\alpha.
	\end{equation}
	Combining \eqref{eqn32} and \eqref{eqn33}, we have $\sum_{v\in V_\theta}\beta_v\ge\frac{13\alpha}{6}$. Summing over $\theta\in[\lambda_I]$, together with Corollary \ref{cor:2}, we have $\Delta_{\mathrm{part}}\ge\Delta_{\rank}\ge 13\lambda_I\alpha/6 >\Delta_{\mathrm{GHW}}=\Delta_{\mathrm{avg}}=\Delta_{\mathrm{MDS}}=2\lambda_I\alpha$.

	It is easy to check that $\mathbf P$ and $\mathbf Q$ can be calculated by the read vectors. Hence, total read bandwidth is $\gamma_R = \lambda_I\left(\frac{\alpha}{6}+\frac{\alpha}{6}+\frac{\alpha}{6}+\alpha+\frac{2\alpha}{3}\right)=\frac{13\lambda_I\alpha}{6}$, which completes the proof.
\end{proof}


\section*{Generative-AI use disclosure}
The authors used OpenAI ChatGPT Astra 6.3 max during the development and preparation of this manuscript to assist with exploring proof strategies, formulating intermediate lemmas, checking calculations, and improving the exposition. The authors assume full responsibility for the mathematical statements, proofs, and references in the manuscript.

\bibliographystyle{IEEEtran}
\bibliography{references}

\end{document}